\documentclass[10pt,aps,prd,twocolumn,superscriptaddress,nofootinbib,longbibliography]{revtex4-2}
\usepackage{amsmath,amssymb,bm}
\usepackage{graphicx}
\usepackage[colorlinks=true,linkcolor=blue!50!black,citecolor=blue!50!black,urlcolor=blue!50!black]{hyperref}
\usepackage{orcidlink}
\usepackage{xcolor}

\newcommand{\ii}{\mathrm{i}}
\newcommand{\dd}{\mathrm{d}}
\newcommand{\Imm}{\operatorname{Im}}
\newcommand{\Ree}{\operatorname{Re}}
\newcommand{\Ncal}{\mathcal{N}}

\newcommand{\Pn}[1][n]{\Ncal_{++}^{(#1)}}
\newcommand{\Fn}[1][n]{\Ncal_{+-}^{(#1)}}
\newcommand{\wpp}[1][\ell]{w_{#1}}
\newcommand{\wpm}[1][\ell]{\tilde w_{#1}}

\definecolor{cpole}{HTML}{D55E00}\definecolor{czero}{HTML}{0072B2}
\definecolor{calg}{HTML}{009E73}\definecolor{cint}{HTML}{56B4E9}
\definecolor{chalf}{HTML}{CC79A7}\definecolor{cabs}{HTML}{C00000}
\definecolor{ccoul}{HTML}{7F7F7F}

\makeatletter\def\footnoterule{\dimen@\skip\footins\multiply\dimen@ 3\divide\dimen@ 10\kern-\dimen@\hrule width 1in\kern\dimen@}\makeatother
\makeatletter
\let\@hangfrom@section@caps\@hangfrom@section
\let\@hangfrom@section\@hangfrom@appendix
\def\@sectioncntformat#1{\csname the#1\endcsname}
\appdef\appendix{%
 \let\@hangfrom@section\@hangfrom@section@caps
 \let\@sectioncntformat\@seccntformat
}
\makeatother
\begin{document}
\raggedbottom

\title{Resummed Gravitational Compton Scattering off Schwarzschild Black Holes}
\author{Giacomo Brunello\,\orcidlink{0009-0004-4788-738X}}
\author{Leonardo Juliano\,\orcidlink{0009-0009-0731-2297}}
\author{Mario Meo\,\orcidlink{0009-0005-5946-0487}}
\affiliation{Scuola Normale Superiore, Piazza dei Cavalieri 7, 56126 Pisa, Italy}
\affiliation{INFN Sezione di Pisa, Largo Pontecorvo 3, 56127 Pisa, Italy}

\date{\today}

\begin{abstract}
We resum gravitational Compton scattering off a Schwarzschild black hole at every real frequency. 
The helicity-flipping $N$-matrix element is given in closed form, and the helicity-preserving one as a one-fold integral summed over its Regge poles and zeros.
We give an explicit formula for every post-Minkowskian (PM) order and evaluate it through 100PM.
At every order the angular dependence is given by harmonic polylogarithms and iterated integrals on one elliptic curve.
Quasinormal modes are logarithmic branch points of the $N$ matrix, and the fundamental one shapes the high-order coefficients.
\end{abstract}

\maketitle

Gravitational waves scattering off a black hole are deflected by its long-range gravitational field and partially absorbed by the horizon. Some are temporarily trapped near the light ring and then re-emitted.
These effects shape the scattering cross section, from the forward Newtonian peak to the glory and orbiting oscillations at large angles~\cite{Futterman:1988ni,Dolan:2008kf,Folacci:2019vtt}. The trapped waves decay as the quasinormal modes (QNMs)~\cite{Vishveshwara:1970zz,Press:1971wr,Chandrasekhar:1975zza,Leaver:1985ax,Kokkotas:1999bd,Berti:2009kk,Konoplya:2011qq}, set by the unstable photon orbit~\cite{Goebel1972,Cardoso:2008bp,Dolan:2009nk,Decanini:2010fz}. In the language of scattering amplitudes, this process is described by gravitational Compton (or Raman) scattering off a massive body. In an effective field theory framework~\cite{Goldberger:2004jt}, the body is a point-like particle moving on a time-like worldline. Finite size effects are encoded in higher-order operators, whose Wilson coefficients characterise the response of the body: tidal deformation and absorption~\cite{Goldberger:2004jt,Goldberger:2005cd,Porto:2007qi,Damour:2009vw,Binnington:2009bb,Kol:2011vg,Porto:2016pyg,Porto:2016zng,Hui:2020xxx,Chia:2020yla,Charalambous:2021mea,Ivanov:2022qqt,Ivanov:2022hlo,Saketh:2023bul,Ivanov:2024sds,IvanovLiParraMartinezZhou2026}. Amplitude and worldline methods developed for the two-body problem~\cite{Cheung:2018wkq,Kosower:2018adc,Bern:2019nnu,Kalin:2020mvi,Mogull:2020sak,DiVecchia:2023frv} have enabled the systematic calculation of the Compton amplitude in the post-Minkowskian (PM) expansion. The amplitude has been computed at 2PM~\cite{Bjerrum-Bohr:2025bqg}, 3PM~\cite{Bautista:2026qse,Bjerrum-Bohr:2026fhs}, 4PM~\cite{Brunello:2026rdk,Bautista:2026fcp} and 5PM~\cite{Brunello:2026lzf} orders. An algorithm for arbitrary order has reached 7PM~\cite{Correia:2026utp}. For spinning bodies, the Compton amplitude has been studied in Refs.~\cite{Chiodaroli:2021eug,Bautista:2021wfy,Bautista:2022wjf,Saketh:2022wap,Cangemi:2022bew,Bjerrum-Bohr:2023jau,Haddad:2023ylx,Cangemi:2023ysz,Bautista:2023sdf,Akpinar:2025byi,Vanhove:2026ofv,Bautista:2026iji}.
The Wilson coefficients are fixed by matching these results to black-hole perturbation theory~\cite{Bautista:2021wfy,Bautista:2022wjf,Saketh:2022wap,Bautista:2026qse,IvanovLiParraMartinezZhou2026,Brunello:2026rdk}. This is performed through the $N$ matrix~\cite{Damgaard:2021ipf,Damgaard:2023ttc,DiVecchia:2023frv,Kim:2025gis,Brandhuber:2025igz}, also known as the \textit{Magnusian}~\cite{Kim:2025gis,Brandhuber:2025igz}, the logarithm of the $S$ matrix. The dynamical tidal response of black holes has been computed to high orders~\cite{Caron-Huot:2025tlq,Combaluzier--Szteinsznaider:2025eoc,Kosmopoulos:2025rfj}. Its logarithms follow from a renormalization group equation~\cite{Caron-Huot:2025tlq,Ivanov:2025ozg,Chang:2026eti,IvanovLiParraMartinezZhou2026}, and its scheme-independent part is known in closed form to all orders~\cite{Solon:2026ubm}.

The PM expansion is a low-frequency expansion in $\epsilon=2GM\omega$, the ratio of the Schwarzschild radius to the reduced wavelength of the wave. As the frequency grows, the wave starts to resolve the light ring, where it can resonate. Such resonances are intrinsically nonperturbative in the frequency and cannot be captured at any finite PM order. The exact black-hole solutions from the Mano--Suzuki--Takasugi (MST) method~\cite{Mano:1996mf,Mano:1996vt,Sasaki:2003xr} (see also Refs.~\cite{Aminov:2020yma,Bonelli:2021uvf,Bautista:2023sdf,Aminov:2024mul}) contain the QNMs. How these enter the perturbative series is still unknown.

In this Letter, we obtain an all-frequency representation of gravitational Compton scattering off a Schwarzschild black hole and derive a constructive formula for its expansion at arbitrary PM order. First, the all-frequency representation is built from the Regge spectrum, the singularities of the phase shifts in complex angular momentum. A Watson transform~\cite{Watson1918,Regge1959,AnderssonThylwe1994,Decanini:2002ha,Folacci:2019vtt} expresses the helicity-preserving element of the $N$ matrix as a sum of one-dimensional integrals determined solely by the positions of the Regge poles and zeros.

The helicity-flipping element is obtained in closed form, as a consequence of Chandrasekhar duality~\cite{Chandrasekhar:1975duality,Chandrasekhar:1985kt}.

Second, at every PM order we reduce the infinite partial-wave sum to finitely many contributions. 
Each coefficient is a finite sum of three terms: a closed-form Coulomb sum, residues in the angular momentum at integer and half-integer values, and finitely many low partial waves. The only input is the MST recurrence. We evaluate the formula through 100PM.

Third, we express the angular dependence at every PM order in terms of harmonic polylogarithms and iterated integrals of Eisenstein series associated with a single elliptic curve, complementing the discussion in \cite{Correia:2026utp}. Finally, each QNM is a logarithmic branch point of the $N$ matrix in the frequency. As a consequence, the PM series, taken with the logarithms of the frequency held fixed in its coefficients, has a finite radius of convergence, and its coefficients encode the fundamental QNM.

\section{Compton amplitude from BHPT}
\label{sec:setup}
We consider the scattering of a graviton of frequency $\omega$ off a Schwarzschild black hole of mass $M$. We decompose the angular dependence in terms of tensor spherical harmonics, with angular momentum $\ell\geq 2$. Under parity they split into two sectors, even ($P=E$) and odd ($P=O$). In each sector the perturbations are described by a single master function $\Psi^P_\ell(r)$ of the radial coordinate $r$, which obeys the Regge--Wheeler ($P=O$) or Zerilli ($P=E$) equation~\cite{Regge:1957td,Zerilli:1970se,Chandrasekhar:1985kt},
\begin{equation}
    \left(\frac{\dd^2}{\dd r_*^2}+\omega^2-V^P_\ell(r)\right)\Psi^P_\ell=0 \, , \qquad \dd r_* \equiv \dd r/ f(r) \, ,
    \label{eq:RWZ}
\end{equation}
and $f(r)\equiv 1-\frac{2GM}{r}$, with scattering boundary conditions:
\begin{equation}
\begin{aligned}
    &\Psi^P_\ell\sim e^{-\ii\omega r_*} \quad r_* \to - \infty \, , \\ &\Psi^P_\ell \sim A^{P,\rm in}_\ell e^{-\ii\omega r_*}+A^{P,\rm out}_\ell e^{\ii\omega r_*} \, \quad r_*\to\infty \, .
    \label{eq:asym}
\end{aligned}
\end{equation}
The asymptotic incoming and outgoing states are related by the $S$ matrix. We work with its logarithm, $\hat{N}=-\ii \log \hat{S}$~\cite{Damgaard:2021ipf,Damgaard:2023ttc,DiVecchia:2023frv,Kim:2025gis,Brandhuber:2025igz}.

In each partial wave, the $S$ matrix is the ratio of the two amplitudes at infinity, normalized by its flat-space value $(-1)^{\ell+1}$:
\begin{equation}
    S^P_\ell=(-1)^{\ell+1}\frac{A^{P,\rm out}_\ell}{A^{P,\rm in}_\ell} \, ,\qquad N^P_\ell=-\ii\log S^P_\ell \, .
    \label{eq:S}
\end{equation}
The asymptotic states are gravitons of definite helicity $h=\pm2$, rather than of definite parity. The $N$ matrix has two independent elements between helicity states: $\Ncal_{++}$ for the helicity-preserving and $\Ncal_{+-}$ for the helicity-flipping case. They are respectively given by the sum and the difference of the two parity elements, with the weights $\wpp=(2\ell+1)P^{(0,4)}_{\ell-2}(\cos\theta)$ and $\wpm=(2\ell+1)P^{(4,0)}_{\ell-2}(\cos\theta)$, where $P^{(a,b)}_n$ are Jacobi polynomials, $\theta$ is the scattering angle and $x\equiv\sin\frac\theta2$:
\begin{equation}
    \begin{split}
    \Ncal_{++}&=\tfrac{\pi}{\omega}(1-x^2)^2\operatorname{Reg}\textstyle\sum_{\ell\ge 2}\wpp\,\left(N^E_\ell+N^O_\ell\right)\,,\\
    \Ncal_{+-}&=\tfrac{\pi}{\omega}x^4 \textstyle\sum_{\ell\ge 2}\wpm\,\left(N^E_\ell-N^O_\ell\right) \, .
    \end{split}
    \label{eq:NhelW}
\end{equation}
Here $\operatorname{Reg}$ stands for Abel regularization, needed since the terms of the sum grow as $\ell^{1/2}\log\ell$ (App.~\ref{app:abel}). The two parities are not independent. The Regge--Wheeler and Zerilli potentials are supersymmetric partners, related by the Chandrasekhar duality~\cite{Chandrasekhar:1975duality,Chandrasekhar:1985kt}, derived from a single superpotential $W_\ell$:
\begin{equation}
    \begin{gathered}V^{O}_\ell=W_\ell^2-\frac{\dd W_\ell}{\dd r_*}-\kappa_\ell^2\, ,\qquad V^{E}_\ell=W_\ell^2+\frac{\dd W_\ell}{\dd r_*}-\kappa_\ell^2\, , \\
    W_\ell \equiv \kappa_\ell+\frac{3GM\,(r-2GM)}{r^2(\eta_\ell \, r+3GM)}\, ,\ \kappa_\ell \equiv \frac{(\ell-1)\ell(\ell+1)(\ell+2)}{12GM}\, .\end{gathered}
    \label{eq:susy}
\end{equation}
Here $\eta_\ell=\frac12(\ell-1)(\ell+2)$. Since $W_\ell\to\kappa_\ell$ at both the horizon and infinity, the map $\dd/\dd r_*+W_\ell$ from odd to even solutions  leaves the incoming amplitude unchanged and only rescales the outgoing one. The two $S$ matrices therefore differ by a pure phase~\cite{Futterman:1988ni,Chandrasekhar:1985kt,Dolan:2007ut}, $\frac{S^E_\ell}{S^O_\ell}=\frac{\kappa_\ell+\ii\omega}{\kappa_\ell-\ii\omega}$.
Hence,
\begin{gather}
    \begin{aligned}\Ncal_{++}&=\tfrac{2\pi}{\omega}(1-x^2)^2\operatorname{Reg}\textstyle\sum_{\ell\ge 2}\wpp\,\Phi_\ell \, ,\\
    \Ncal_{+-}&=\tfrac{2\pi}{\omega}x^4\textstyle\sum_{\ell\ge 2}\wpm\,\arctan\frac{\omega}{\kappa_\ell}\, ,\end{aligned}\label{eq:pw}
\end{gather}
with the parity-averaged phase
\begin{equation} \label{eq:Phi}
    \Phi_\ell=-\ii\log S^O_\ell+\arctan\frac{\omega}{\kappa_\ell}.
\end{equation}
The helicity-flipping sum has elementary terms; the helicity-preserving one needs $\Phi_\ell$ for every $\ell$.

\section{Nonperturbative structure} \label{sec:nonpert}
\begin{figure}[t]\centering
 \includegraphics[width=\columnwidth]{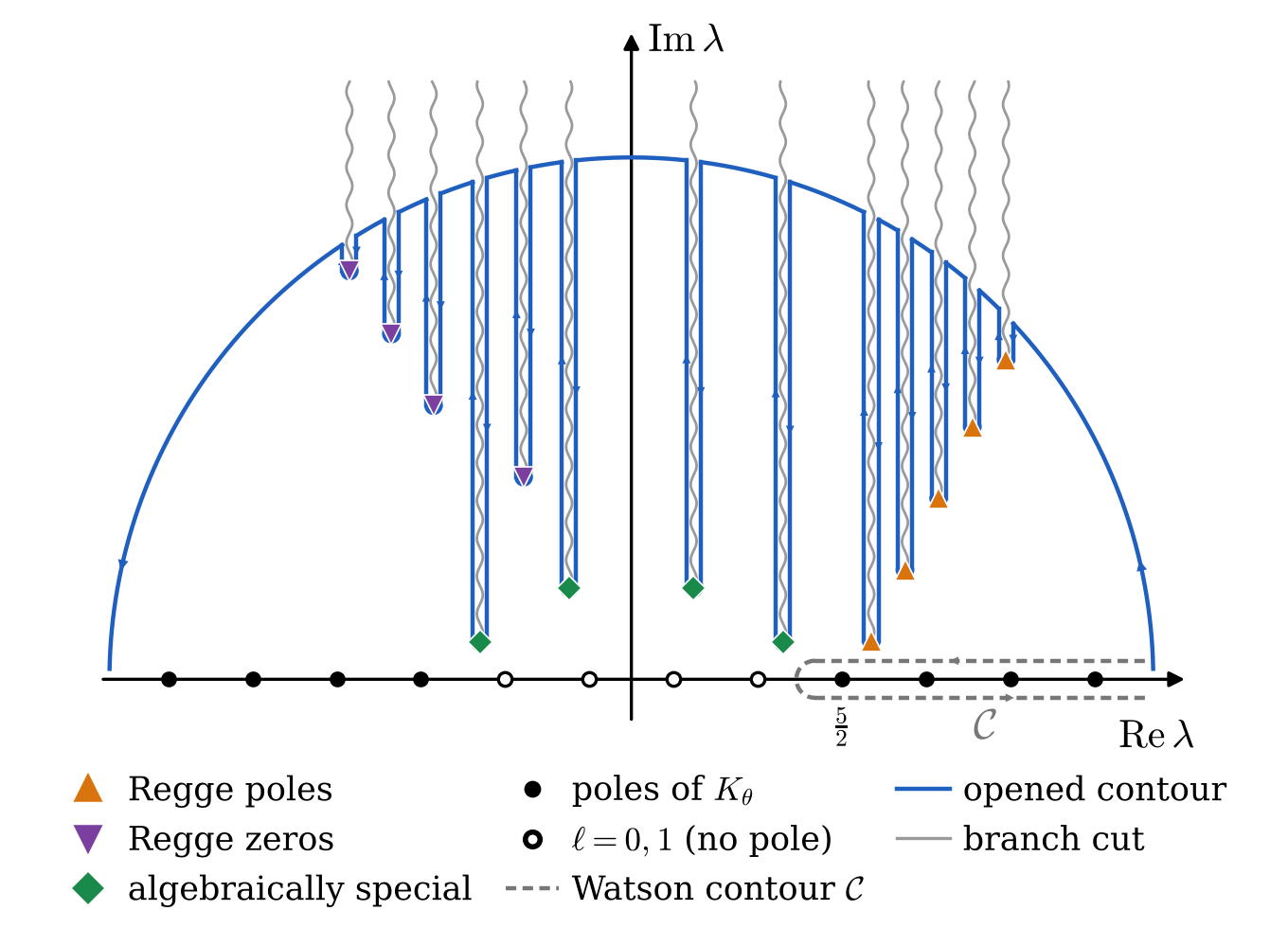}
 \caption{The complex $\lambda=\ell+\frac12$ plane. The Watson contour $\mathcal C$ (dashed) encloses the poles of $K^-_\theta$ at $\lambda\ge\frac52$. Opened into the upper half plane (blue), $\mathcal C$ wraps the vertical cut from each Regge pole, Regge zero and algebraically special point, each of which contributes one integral along its cut.
 }
 \label{fig:contour}
\end{figure}
The partial-wave series can be resummed at finite frequency. By spherical symmetry, the radial equation~\eqref{eq:RWZ} depends on $\ell$ only through $\ell(\ell+1)=\lambda^2-\frac14$, with $\lambda=\ell+\tfrac12$, so every radial quantity is even in $\lambda$. For the helicity-preserving element we continue $\Phi_\ell$ to complex angular momentum, where the sum becomes a contour integral:
\begin{equation}
    \sum_{\ell\ge2}\wpp\,\Phi_\ell=-\oint_{\mathcal C}\frac{\dd\lambda}{2\pi\ii}\,K^-_\theta(\lambda)\,\Phi(\lambda) \, ,
    \label{eq:watson}
\end{equation}
with $\mathcal C$ encircling the physical points counterclockwise (Fig.~\ref{fig:contour}). 
This is known as the Watson transform~\cite{Regge1959,Watson1918,AnderssonThylwe1994,Decanini:2002ha}. 
The kernel is one of a pair, built from the \textit{resolvent} $G(\ell,x)=\sum_{\ell'\ge2}\wpp[\ell']/(\ell'-\ell)$:
\begin{equation}
    K^\pm_\theta(\lambda)=G\bigl(\lambda-\tfrac12,x\bigr)\pm G\bigl(-\lambda-\tfrac12,x\bigr) \, .
    \label{eq:Kpm}
\end{equation}
Both $K^{\pm}_{\theta}$ have residues $-\wpp$ at $\lambda=\ell+\frac12$, and residues $\pm\wpp$ at the mirror points $\lambda=-\ell-\frac12$. To evaluate Eq.~\eqref{eq:watson}, $\mathcal C$ is deformed away from the physical poles. By Cauchy's theorem the integral then equals the sum over the other singularities of the integrand, which include the mirror poles of the kernel. If the kernel has the same parity as the summand, the mirror poles cancel the physical sum and the residue theorem gives no information. $A^{\rm P, out}_{\ell}$, $A^{\rm P, in}_{\ell}$ and $\kappa_\ell$ are even in $\lambda$ from spherical symmetry, but the flat-space factor $(-1)^{\ell+1}$ is not, and contributes $\pi\lambda+\frac\pi2$ to $\Phi$. 
So $\Phi-\pi\lambda$ is even, and therefore we use Eq.~\eqref{eq:watson} with the odd kernel,
\begin{equation}
    K^-_\theta(\lambda)=\frac{\pi\lambda(\lambda^2-\frac14)(\lambda^2-\frac94)}{12\cos\pi\lambda}\,{}_2F_1\Bigl(\tfrac52-\lambda,\tfrac52+\lambda;5;\cos^2\tfrac\theta2\Bigr) \, .
    \label{eq:kernel}
\end{equation}
The prefactor vanishes at $\lambda=\frac12,\frac32$, so $\ell=0,1$ do not contribute. 

\paragraph{The spectrum} The $S$ matrix~\eqref{eq:S} is a ratio of two amplitudes, entire in $\lambda^2$ and growing at most exponentially in $\lambda$. By Hadamard's theorem (App.~\ref{app:tools}) each amplitude is fixed by its zeros $\lambda'^2$. With the parity term of Eq.~\eqref{eq:Phi}, the phase becomes a sum of logarithms over a discrete set of points, the Regge spectrum:
\begin{equation}
    \Phi({\lambda})=\pi\lambda+\text{const}+\ii\sum_{\lambda'}c_{\lambda'}\log\Bigl(1-\frac{\lambda^2}{\lambda'^2}\Bigr) \, , 
    \label{eq:logs}
\end{equation}
with $\Imm\lambda'>0$. There are three families of points: 1. Regge poles ($c_{\lambda'}=+1$), where the wave ingoing at the horizon is purely outgoing at infinity; 2. Regge zeros ($c_{\lambda'}=-1$), where an incident wave is entirely absorbed; 3. algebraically special points ($c_{\lambda'}=-\frac12$), the four values $\lambda^2=\frac54\pm\sqrt{1\pm6\ii\epsilon}$ where $\kappa_\ell=\pm\ii\omega$. At $\kappa_\ell=\ii\omega$ also $A^{O,\rm out}_\ell$ vanishes, since the Chandrasekhar map annihilates the odd solution there~\cite{Couch:1973zc,Chandrasekhar:1984mgh}. The first two families depend on the radial dynamics: at given $\epsilon$ they are the roots of Leaver-type continued fractions~\cite{Leaver:1985ax,Decanini:2002ha} (App.~\ref{app:spectral}). The constant in Eq.~\eqref{eq:logs} drops out of the regularized sum, while the linear term $\pi\lambda$ gives the first, spectrum-independent term of Eq.~\eqref{eq:master} (App.~\ref{app:abel}).

\paragraph{Opening the contour} Opening $\mathcal C$ away from the real axis, where the kernel decays, the contour wraps around every cut (Fig.~\ref{fig:contour}).
 The discontinuity of a logarithm across its cut is $2\pi\ii$, so each point of the spectrum contributes the integral of $K^-_\theta$ alone along its cut. The two half planes contribute equally, since the kernel is odd and the logarithms are even, so only $\Imm\lambda'>0$ is kept. 

\paragraph{Helicity-flipping element}
For the helicity-flipping element no spectrum is needed. The derivative in $\epsilon$ of the phase entering Eq.~\eqref{eq:pw}, $\arctan(\omega/\kappa_\ell)$, is a rational function of $\lambda$ with poles only at the four algebraically special points. We sum this derivative over $\ell$ and then integrate back the result in $\epsilon$. 

\paragraph{Result}
The two elements are
\begin{widetext}
\begin{gather}
    \Ncal_{++}(x)=\frac{2\pi}{\omega}(1-x^2)^2\,\biggl[-\frac{\pi(1+4x)}{4x^3(1+x)^4}+\frac{\ii\pi}{12}\sum_{\lambda'}c_{\lambda'}\int_{\lambda'}^{\lambda'+\ii\infty}\!\dd u\;\frac{u\,(u^2-\frac14)(u^2-\frac94)}{\cos\pi u}\;{}_2F_1\Bigl(\tfrac52-u,\tfrac52+u;5;1-x^2\Bigr)\biggr] \, ,\label{eq:master}\\[6pt]
    \Ncal_{+-}(x)=\frac{6\pi^2}{\omega}x^4\int_0^{\epsilon}\!\dd\epsilon'\;\Ree\Biggl[\frac{1}{\sqrt{1-6\ii\epsilon'}}\sum_{\sigma=\pm1}\sigma\,\frac{{}_2F_1\bigl(\frac52-\mu_\sigma,\frac52+\mu_\sigma;1;1-x^2\bigr)}{\cos\pi\mu_\sigma}\Biggr] \, ,\qquad \mu_\sigma=\sqrt{\tfrac54+\sigma\sqrt{1-6\ii\epsilon'}}\,.\label{eq:flip}
    \end{gather}
\end{widetext}
Eq.~\eqref{eq:master} expresses the preserving element through the positions of the Regge spectrum alone, each point entering through one logarithmic cut with weight $c_{\lambda'}$.

\paragraph{Light ring} Eq.~\eqref{eq:master} also holds at high frequency, where the PM expansion fails. Near backward scattering, $\theta\to\pi$ ($x\to1$), only the Regge poles contribute (neither zeros nor algebraically special modes), to leading order in $1/\epsilon$. Their contribution corresponds to waves trapped at the light ring, with complex angular momenta $\lambda_j\simeq\frac{3\sqrt3}2\epsilon+\ii \left(j+\frac12\right) + \mathcal{O}(\epsilon^{-1})$~\cite{Decanini:2010fz,Dolan:2009nk}. The real part is the critical impact parameter $3\sqrt3\,GM$ times $\omega$, while the imaginary part comes from the instability of the orbit~\cite{Trestini:2026wxp}. In this limit one obtains (App.~\ref{app:lightring}):
\begin{equation}
    \Ncal_{++}(\theta\sim \pi)\simeq-\frac{6\sqrt3\,\pi\, GM}{ \sinh\frac\pi2}\,e^{\frac{3\sqrt3}{2}\ii\pi\epsilon}\,J_4\bigl(\tfrac{3\sqrt3}{2}\epsilon\,(\pi-\theta)\bigr) \, ,
    \label{eq:lightringmain}
\end{equation}
where $J_4$ is a Bessel function. 

\section{From the spectrum to every PM order} \label{sec:everyorder}
The matrix elements admit a PM expansion,
\begin{equation}
    \Ncal_{+\pm}(x)=\frac{2\pi}\omega\,p_{\pm}(x)\sum_{n\ge1}\epsilon^n\,\Ncal^{(n)}_{+\pm} \, ,
    \label{eq:PMexp}
\end{equation}
with $p_+(x)=(1-x^2)^2$ and $p_-(x)=x^4$. We expand the phase $\Phi_\ell$ of Eq.~\eqref{eq:Phi} in $\epsilon$ and then sum over $\ell$. At distances $2GM\ll r\ll1/\omega$ a partial wave has two components, the analogues of $r^\ell$ and $r^{-\ell-1}$: the first defines the far zone while the second, induced by the horizon through the ingoing condition, defines the near zone. The phase splits accordingly,
\begin{equation}
    \Phi_\ell=\Phi_\ell^{\rm far}+\Phi_\ell^{\rm near} \, ,\qquad \Phi_\ell^{\rm near}=\mathcal{O}(\epsilon^{2\ell+2}) \, . 
    \label{eq:split}
\end{equation}
We characterize both zones following MST~\cite{Mano:1996mf,Mano:1996vt,Sasaki:2003xr} (App.~\ref{app:mst}).

\paragraph{Far zone} The far-zone phase is
\begin{equation}
    \Phi_\ell^{\rm far}=\Phi^{\rm N}(\nu)+\Phi^{\rm R} \, ,\qquad \Phi^{\rm R}=\pi(\ell-\nu)+Q \, ,
    \label{eq:farzone}
\end{equation}
where
\begin{equation}
    \Phi^{\rm N}(\nu)=\epsilon(2\log2\epsilon-1)-\frac\ii2\log\frac{\Gamma(\nu-1-\ii\epsilon)\,\Gamma(\nu+3-\ii\epsilon)}{\Gamma(\nu-1+\ii\epsilon)\,\Gamma(\nu+3+\ii\epsilon)}
    \label{eq:coulomb}
\end{equation}
is the phase of a spin-two Coulomb wave of index $\nu$, the so-called \textit{renormalized angular momentum}. Its $\ell$-independent term $\epsilon(2\log2\epsilon-1)$ drops out of the Abel sum. In the remainder $\Phi^{\rm R}$, both $\nu(\ell)=\ell+\sum_{k}\nu_{2k}(\ell)\,\epsilon^{2k}$ and $Q(\ell)$, which is odd in $\epsilon$, follow from the MST recurrence and are rational in $\ell$ at every order (App.~\ref{app:mst}). At fixed order in $\epsilon$ the phase has no branch points: the remainder $\Phi^{\rm R}$ is rational in $\lambda$, with poles at $\lambda_0\in\frac12\mathbb Z$. The coefficient $\nu_{2k}$ is odd in $\lambda$ and $Q_{2k+1}$ is even, so even orders are summed with the even kernel $K^+_\theta$ and odd orders with the odd kernel $K^-_\theta$. The Coulomb part is not rational in $\ell$ and is summed separately: order by order it is a combination of polygamma functions of $\ell$ (Sec.~\ref{sec:fspace}). 

For the modes $\ell\le L_n = \max\left(1, \lfloor \frac{n-2}{2} \rfloor \right)$, the far-zone phase has poles that cancel with the near zone. These modes are kept with their full phase and excluded from the kernel, $K^\pm_\theta\to K^\pm_{L_n}$. The PM coefficient of order $n$ is then
\begin{equation}
    \begin{split}
        \Pn  = & \sum_{\ell>L_n}\wpp\,[\epsilon^n]\Phi^{\rm N}(\nu_\ell)+\sum_{\ell=2}^{L_n}\wpp\,[\epsilon^n]\Phi_\ell\\
               & +\frac12\sum_{|\lambda_0|\le n/2}\operatorname*{Res}_{\lambda=\lambda_0}\Bigl[\Phi^{\rm R}_n\,K^\pm_{L_n}(\lambda)\Bigr]  \, ,
    \end{split}
 \label{eq:Pn}
\end{equation}
with $\Phi^{\rm R}_n\equiv[\epsilon^n]\Phi^{\rm R}$, equal to $-\pi\nu_n(\ell)$ at even $n$ and $Q_n(\ell)$ at odd $n$, and the plus (minus) sign kernel at even (odd) $n$.

Eq.~\eqref{eq:Pn} needs no input beyond the MST recurrence (App.~\ref{app:everyorder}).
We evaluate it up to $100$PM, reproducing the fourth- and fifth-order results~\cite{Brunello:2026rdk,Bautista:2026fcp,Brunello:2026lzf} and the $N$ matrix of Ref.~\cite{Correia:2026utp} up to seventh order.
The results are collected in the git repository~\cite{Brunello:2026git}.

Expanding Eq.~\eqref{eq:pw} in $\epsilon$, each odd power is given as a sum of four residues, corresponding to the $\epsilon\to0$ limits of the algebraically special points
\begin{equation}
    \begin{split}
    \Fn={}&\frac{(-1)^{\frac{n-1}2}6^n}{n}\sum_{\lambda_0=\pm\frac12,\pm\frac32}\operatorname*{Res}_{\lambda=\lambda_0}\frac{\pi\lambda}{\cos\pi\lambda}\\
    &\times\frac{{}_2F_1\bigl(\frac52-\lambda,\frac52+\lambda;1;\cos^2\frac\theta2\bigr)}{(\lambda^2-\frac14)^n(\lambda^2-\frac94)^n} \, .
    \end{split}
    \label{eq:Fn}
\end{equation}
For even $n$, $\Fn=0$, since the arctangent is odd in $\epsilon$.

\paragraph{Absorption} The near zone carries the absorption by the horizon. Since the ratio $S^E/S^O$ is a pure phase, the $\Fn$ element is real at every frequency, and all absorptive effects are contained in $\Pn$. Absorptive effects starts at $\epsilon^6$ ($\ell=2$), in agreement with Refs.~\cite{Starobinsky:1973churilov,Page:1976df,Correia:2026utp} (App.~\ref{app:absorption}).

\section{Function space} \label{sec:fspace}
At every PM order the function space of Eq.~\eqref{eq:Pn} is given in terms of harmonic polylogarithms and iterated integrals of modular forms on one elliptic curve.

The sum over $\ell$ in Eq.~\eqref{eq:Pn} can be written in terms of two families of functions of the angle, one for each part of the far zone. 
The rational part $\Phi^{\rm R}$ needs the resolvent $G$ of Eq.~\eqref{eq:Kpm}. The Coulomb part $\Phi^{\rm N}$ expands in polygamma functions of $\ell$, and needs 
\begin{equation}
    \begin{split}
\Psi_m(\ell,x)=\sum_{\ell'\ge2}\frac{w_{\ell'}}{\ell'-\ell} \,\psi^{(m)}(\ell'+1) \,,
    \end{split}
    \label{eq:families}
\end{equation}
with $\psi^{(m)}(z)=\dd^{m+1}\log\Gamma(z)/\dd z^{m+1}$. In both cases Eq.~\eqref{eq:Pn} requires a finite number of derivatives in $\ell$, at integer and half-integer $\ell_0=\lambda_0-\frac12$.

The resolvent can be written in integral form as the Mellin transform of the generating function $W$ of the weights,
\begin{equation}
    \begin{gathered}G(\ell,x)=\int_0^1\!\dd Z\,Z^{1-\ell}\,W(Z,x) \, ,\\ W(Z,x)=\sum_{\ell\ge2}\wpp Z^{\ell-2}=\frac{16\,(1-Z)\,(1+Z+4R)}{R^3\,(1+Z+R)^4} \, ,\end{gathered}
    \label{eq:Gmellin}
\end{equation}
with $R=\sqrt{(1-Z)^2+4x^2Z}$. Each derivative in $\ell$ brings down one power of $\log Z$, so the derivatives of $G$ belong to a family of \textit{twisted period integrals} 
\begin{equation}
    \begin{gathered}
    \partial_\ell^kG(\ell_0,x)=I_{1-\ell_0,k}(x) \, ,\\
    I_{a,k}(x)=\int_0^1\!\dd Z\,Z^{a}\,(-\log Z)^k\,W(Z,x) \, ,
    \end{gathered}
    \label{eq:twisted}
\end{equation}
where the factor $Z^a$ is the twist. The $\Psi_m$ are two-fold integrals of the same kind, for $m\ge1$,
\begin{equation}
    \begin{aligned}
    \partial_\ell^k\Psi_m(\ell_0,x)={}&(-1)^{m+1}\!\int_0^1\!\frac{\dd\zeta}{1-\zeta}\,\zeta^{\ell_0}(-\log\zeta)^m\\
    &\times\int_0^\zeta\!\dd Z\,Z^{1-\ell_0}\log^k\!\frac{\zeta}{Z}\;W(Z,x) \, .
    \end{aligned}
    \label{eq:twistedPsi}
\end{equation}
Exchanging the two integrations gives integrals of the same form, with $(-\log Z)^k$ replaced by polylogarithms of $Z$ at integer $\ell_0$, and of $\sqrt Z$ at half-integer $\ell_0$. 

The function space is classified by the twist $Z^{1-\ell_0}$.
For integer $\ell_0$, which describes the physical waves, the twist is rational and the only square root is $R$, which is rationalized by $R=1+mZ$. The integrals are then iterated integrals of $\dd\log$ forms with alphabet $\{x,\,1-x,\,1+x\}$, that is, harmonic polylogarithms of $x$ with letters $0,\pm1$.
For half-integer $\ell_0$, i.e.\ integer $\lambda_0$, the twist adds $\sqrt Z$, and the two square roots together define the elliptic curve~\cite{Brunello:2026rdk,Bautista:2026fcp,Correia:2026utp}:
\begin{equation}
    y^2=v(1-v)\bigl(1-(1-x^2)\,v\bigr) \, ,
    \label{eq:curve}
\end{equation}
of modulus $1-x^2$, where $v\equiv 2/(1+Z+R)$. Integration by parts relates integrals whose exponents $a$ differ by integers, with coefficients rational in $x$. For each $k$ two masters remain in each sector: $I_{1,k}$ and $I_{2,k}$ at the integer points, $I_{\frac12,k}$ and $I_{\frac32,k}$ at the half-integer ones.  

In terms of the period $\tau=\ii\,K(x^2)/ K(1-x^2)$ and of $q=e^{\ii\pi\tau}$, 
the elliptic functions are iterated integrals of modular forms~\cite{Adams:2017ejb},
\begin{equation}
    \mathcal I(f_1,\dots,f_k;\tau)=\int_{\ii\infty}^{\tau}\!\dd z\,f_1(z)\,\mathcal I(f_2,\dots,f_k;z) \,  ,
    \label{eq:iterated}
\end{equation}
with $\mathcal I(;\tau)=1$, regularised at the cusp, the functions $f_i$ are
\begin{equation}
    f_i\in\bigl\{1,\ \vartheta_2^4,\ \vartheta_4^4,\ \vartheta_3^2\vartheta_4^2,\ \vartheta_2^4\vartheta_3^2,\ \vartheta_2^4\vartheta_4^2,\ \vartheta_2^4\vartheta_4^4\bigr\} \,  ,
    \label{eq:alphabet}
\end{equation}
where the Jacobi theta constants are
\begin{equation}
    \begin{gathered}
    \vartheta_2=\sum_{n\in\mathbb Z}q^{(n+\frac12)^2}\, , \ \ \vartheta_3=\sum_{n\in\mathbb Z}q^{n^2}\, ,\, \ \
    \vartheta_4=\sum_{n\in\mathbb Z}(-1)^nq^{n^2} \, .
    \end{gathered}
    \label{eq:thetas}
\end{equation}
The letters are Eisenstein series of level four~\cite{Zagier2008}, of weights two, three and four. Those of weight two are the polylogarithmic letters $\dd\log x$ and $\dd\log(1\mp x)$ written in $\tau$, those of weight three are their products with the period $K(1-x^2)$, and the one of weight four is the Wronskian of the curve (App.~\ref{app:letters}). Each power of $\log Z$ adds one integration. No cusp form is needed as an integration letter. The alphabet is the same at every order: each power of $\log Z$, or polygamma insertion, adds one integration with the same differential equation, and therefore with the same kernels, so the words get longer but no letter is added.

At every order, the helicity-preserving coefficient is a combination of three kinds of functions,
\begin{equation}
    \begin{aligned}
    \Pn\in{}&\mathcal R\bigl[K^{\pm1},E\bigr]\bigl\langle\mathcal I(f_1,\dots,f_k;\tau)\bigr\rangle\\
    &+\mathcal R\,\bigl\langle H_{a_1,\dots,a_w}(x)\bigr\rangle_{a_i\in\{0,\pm1\}}+\mathcal R \, ,
    \end{aligned}
    \label{eq:fspres}
\end{equation}
with $K$ and $E$ the elliptic integrals of parameter $1-x^2$. Here $\mathcal R$ denotes the rational functions of $x$, with numerical coefficients built from $\pi$, $\Lambda \equiv \log2\epsilon+\gamma_E$, odd zeta values and polylogarithms at fourth roots of unity, and $H$ are harmonic polylogarithms~\cite{Remiddi:1999ew}. The near zone enters only through the low waves, which are polynomials in $x^2$: it brings no new function of the angle, only numbers. The flipping element is never elliptic: its coefficients are the polylogarithms $\mathrm{Li}_{2,\dots,2}$ and $\mathrm{Li}_{1,2,\dots,2}$ of argument $1-x^2$, as follows by expanding Eq.~\eqref{eq:Fn}. Ref.~\cite{Correia:2026utp} showed that the amplitude is given by elliptic polylogarithms on the same curve at every order; Eq.~\eqref{eq:fspres} identifies their alphabet.

\section{Quasinormal modes} \label{sec:qnm}
\begin{figure}[!ht]\centering
 \includegraphics[width=0.76\columnwidth]{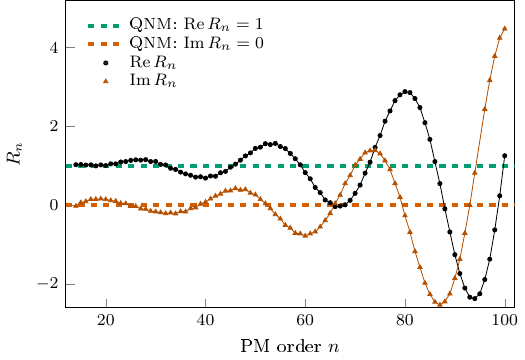}
 \caption{$R_n:=\ii n\epsilon_q^n\Pn(x,\Lambda_q)/5$, at $x=0.8$. Symbols describe the real and imaginary parts of the partial-wave sum.
Horizontal lines represent the $\omega_{20}$ contribution alone. The mode predicts $\Ree R_n=1$ (dashed) and $\Imm R_n=0$.}
 \label{fig:largeorder}
\end{figure}

QNM and Regge poles are zeros of the same incoming amplitude $A^{\rm in}(\lambda,\omega)$. At a quasinormal frequency $\omega_{\ell n}$, with $\mathfrak{n}$ the overtone number, a Regge trajectory reaches the physical angular momentum $\lambda_j(\omega_{\ell \mathfrak{n}})=\ell+\tfrac12$~\cite{Dolan:2009nk,Decanini:2010fz,Regge1959,Decanini:2002ha}. Both parities of $S_\ell$ have a simple pole there and at $-\omega^*_{\ell n}$~\cite{Chandrasekhar:1975zza}. Near $\omega_{\ell \mathfrak{n}}$ the helicity-preserving Magnusian is therefore written as
\begin{equation}
    \Ncal_{++}\simeq\frac{2\pi\ii}{\omega}(1-x^2)^2\,\wpp
    \log\!\left(1-\frac{\omega}{\omega_{\ell \mathfrak{n}}}\right)+ \text{regular} \, ,
    \label{eq:qnmlocal}
\end{equation}
where the remainder is regular at $\omega_{\ell \mathfrak{n}}$. The relevant singularity is the QNM closest to the origin, i.e.\ $(\ell=2, \mathfrak{n}=0)$, at~\cite{Leaver:1985ax}
\begin{equation}
    \epsilon_{q}\equiv2GM\omega_{20}\simeq0.75-0.18\,\ii \, .
\end{equation}
For $12\lesssim n\lesssim30$ this singularity alone reproduces the PM coefficients to good accuracy (Fig.~\ref{fig:largeorder}), as we will see in the following. For the helicity-flipping sector, the common logarithm cancels in the parity difference that gives $\Ncal_{+-}$ in Eq.~\eqref{eq:pw}. Its PM series converges up to the first algebraically special frequencies, $\omega=\pm\ii\kappa_2$, at $|\epsilon|=4$. QNMs are not relevant in this sector.

\paragraph{PM coefficients} $\Ncal_{++}^{(n)}$ contains powers of $\Lambda(\epsilon)=\log(2\epsilon)+\gamma_E$. We evaluate them at $\Lambda_q\equiv\Lambda(\epsilon_q)$, as explained in App.~\ref{app:mst}.
The radius of convergence and its large-order behavior refer to this series at $\Lambda=\Lambda_q$.
Since $\wpp[2] = 5$ in Eq.~\eqref{eq:qnmlocal}, expanding $5\ii\log(1-\epsilon/\epsilon_q)$ around zero then gives the contribution of the mode at order $n$:
\begin{equation}
    \left.\Pn(x,\Lambda_q)\right|_{\rm QNM}
    =-\frac{5\ii}{n\,\epsilon_q^{\,n}} \, .
    \label{eq:largeorder}
\end{equation}
\paragraph{The band edge}
Fig.~\ref{fig:largeorder} shows that the ratio departs starting at 30PM. This comes from the band edges (App.~\ref{app:mst}). For $\ell=2$ the renormalized angular momentum $\nu$ decreases from $2$ until it meets the branch $3-\nu$ at $\nu=\tfrac32$.
The band edge $\epsilon_c$ is not a singularity of the complete Magnusian: the far and the near zone cancel it, but only with $\Lambda=\Lambda(\epsilon)$.
At fixed $\Lambda=\Lambda_q$ the cancellation is incomplete, so $\pm\epsilon_c$ are singularities of the series whose coefficients we compute (App.~\ref{app:everyorder}).
The edges at $\pm\epsilon_c$ contribute terms proportional to $n^{-1/2}(\pm\epsilon_c)^{-n}$, for $n\lesssim10^3$.
Since $\epsilon_c<|\epsilon_q|$, they set the asymptotic growth and the radius of convergence.

\section{Conclusions}
We have resummed gravitational Compton scattering off a Schwarzschild black hole at every real frequency. The helicity-flipping element is given in closed form, while the preserving one is fixed by the positions of the Regge poles and zeros alone. At every PM order, the infinite partial-wave sum reduces to a closed-form Coulomb sum and a finite number of residues and low partial waves, with the MST recurrence as the only input. We evaluated the PM coefficients through 100PM. The angular dependence is given by harmonic polylogarithms and iterated integrals of Eisenstein series on a single elliptic curve. Finally, the QNM are logarithmic branch points of the $N$ matrix and their effect can be seen in the growth of the PM coefficients. Several directions are open. The same techniques can be applied to Kerr black holes, where the dynamics is governed by the Teukolsky equation~\cite{Teukolsky:1973ha} and the MST method applies as well~\cite{Mano:1996vt,Mano:1996gn}. 

The Compton amplitude can be used as a building block for two-body observables. 
Its resummation opens up the possibility of computing gravitational waveforms exact in self-force orders and of extracting the effect of QNMs during the inspiral phase.

\begin{acknowledgments}
We would like to thank Sid Smith and Enrico Trincherini for useful discussions and collaboration on related projects. The authors thank Bruno Bucciotti, Stefano de Angelis, Riccardo Gonzo and Pierpaolo Mastrolia for useful comments on the draft. 

G.B.'s research is supported by the Italian MIUR under contract 20223ANFHR (PRIN2022), by the ERC (NOTIMEFORCOSMO, 101126304), and by the INFN initiatives \textit{Amplitudes} and \textit{TPPC}.
L.J. is partly supported by the Italian MIUR under contract 20223ANFHR (PRIN2022). M.M.'s research is supported by the ERC (NOTIMEFORCOSMO, 101126304).

AI tools were used to assist the automation of computational codes and the editing of this work. All scientific results were independently verified by the authors, who also take full responsibility for their interpretation.

\end{acknowledgments}

\bibliography{binary}

@article{Bautista:2026qse,
    author = "Bautista, Yilber Fabian and Driesse, Mathias and Haddad, Kays and Jakobsen, Gustav Uhre",
    title = "{Gravitational wave scattering in spinless WQFT}",
    eprint = "2602.06125",
    archivePrefix = "arXiv",
    primaryClass = "hep-th",
    reportNumber = "HU-EP-26/05",
    doi = "10.1007/JHEP05(2026)252",
    journal = "JHEP",
    volume = "2026",
    number = "05",
    pages = "252",
    year = "2026"
}

@article{Mogull:2020sak,
    author = "Mogull, Gustav and Plefka, Jan and Steinhoff, Jan",
    title = "{Classical black hole scattering from a worldline quantum field theory}",
    eprint = "2010.02865",
    archivePrefix = "arXiv",
    primaryClass = "hep-th",
    reportNumber = "UUITP-37/20, HU-EP-20/22-RTG",
    doi = "10.1007/JHEP02(2021)048",
    journal = "JHEP",
    volume = "2021",
    number = "02",
    pages = "048",
    year = "2021"
}

@article{Bjerrum-Bohr:2025bqg,
    author = "Bjerrum-Bohr, N. Emil J. and Chen, Gang and Eriksen, Carl Jordan and Shah, Nabha",
    title = "{The gravitational Compton amplitude from flat and curved spacetimes at second post-Minkowskian order}",
    eprint = "2506.19705",
    archivePrefix = "arXiv",
    primaryClass = "hep-th",
    doi = "10.1007/JHEP10(2025)235",
    journal = "JHEP",
    volume = "2025",
    number = "10",
    pages = "235",
    year = "2025"
}

@article{Regge:1957td,
    author = "Regge, Tullio and Wheeler, John A.",
    title = "{Stability of a Schwarzschild singularity}",
    doi = "10.1103/PhysRev.108.1063",
    journal = "Phys. Rev.",
    volume = "108",
    pages = "1063--1069",
    year = "1957"
}

@article{Zerilli:1970se,
    author = "Zerilli, Frank J.",
    title = "{Effective Potential for Even-Parity Regge-Wheeler Gravitational Perturbation Equations}",
    doi = "10.1103/PhysRevLett.24.737",
    journal = "Phys. Rev. Lett.",
    volume = "24",
    pages = "737--738",
    year = "1970"
}

@article{Teukolsky:1973ha,
    author = "Teukolsky, Saul A.",
    title = "{Perturbations of a rotating black hole. 1. Fundamental equations for gravitational electromagnetic and neutrino field perturbations}",
    doi = "10.1086/152444",
    journal = "Astrophys. J.",
    volume = "185",
    pages = "635--647",
    year = "1973"
}

@article{Mano:1996vt,
    author = "Mano, Shuhei and Suzuki, Hisao and Takasugi, Eiichi",
    title = "{Analytic solutions of the Teukolsky equation and their low frequency expansions}",
    eprint = "gr-qc/9603020",
    archivePrefix = "arXiv",
    reportNumber = "OU-HET-238",
    doi = "10.1143/PTP.95.1079",
    journal = "Prog. Theor. Phys.",
    volume = "95",
    pages = "1079--1096",
    year = "1996"
}

@article{Goldberger:2004jt,
    author = "Goldberger, Walter D. and Rothstein, Ira Z.",
    title = "{An Effective Field Theory of Gravity for Extended Objects}",
    eprint = "hep-th/0409156",
    archivePrefix = "arXiv",
    doi = "10.1103/PhysRevD.73.104029",
    journal = "Phys. Rev. D",
    volume = "73",
    pages = "104029",
    year = "2006"
}

@article{Bjerrum-Bohr:2026fhs,
    author = "Bjerrum-Bohr, N. Emil J. and Chen, Gang and Eriksen, Carl Jordan and Shah, Nabha",
    title = "{From the Gravitational Compton Amplitude to Black Hole Perturbation Theory}",
    eprint = "2602.06947",
    archivePrefix = "arXiv",
    primaryClass = "hep-th",
    reportNumber = "HU-EP-26/07-RTG",
    doi = "10.1103/f939-mjhj",
    journal = "Phys. Rev. Lett.",
    volume = "137",
    pages = "131601",
    year = "2026"
}

@article{Ivanov:2022qqt,
    author = "Ivanov, Mikhail M. and Zhou, Zihan",
    title = "{Vanishing of Black Hole Tidal Love Numbers from Scattering Amplitudes}",
    eprint = "2209.14324",
    archivePrefix = "arXiv",
    primaryClass = "hep-th",
    doi = "10.1103/PhysRevLett.130.091403",
    journal = "Phys. Rev. Lett.",
    volume = "130",
    number = "9",
    pages = "091403",
    year = "2023"
}

@article{Saketh:2023bul,
    author = "Saketh, M. V. S. and Zhou, Zihan and Ivanov, Mikhail M.",
    title = "{Dynamical tidal response of Kerr black holes from scattering amplitudes}",
    eprint = "2307.10391",
    archivePrefix = "arXiv",
    primaryClass = "hep-th",
    doi = "10.1103/PhysRevD.109.064058",
    journal = "Phys. Rev. D",
    volume = "109",
    number = "6",
    pages = "064058",
    year = "2024"
}

@article{Ivanov:2024sds,
    author = "Ivanov, Mikhail M. and Li, Yue-Zhou and Parra-Martinez, Julio and Zhou, Zihan",
    title = "{Gravitational Raman Scattering in Effective Field Theory: A Scalar Tidal Matching at $O(G^3)$}",
    eprint = "2401.08752",
    archivePrefix = "arXiv",
    primaryClass = "hep-th",
    reportNumber = "MIT-CTP/5664",
    doi = "10.1103/PhysRevLett.132.131401",
    journal = "Phys. Rev. Lett.",
    volume = "132",
    number = "13",
    pages = "131401",
    year = "2024",
    note = "[Erratum: \href{https://doi.org/10.1103/PhysRevLett.134.159901}{Phys.\ Rev.\ Lett.\ \textbf{134}, 159901(E) (2025)}]",
}

@article{Caron-Huot:2025tlq,
    author = "Caron-Huot, Simon and Correia, Miguel and Isabella, Giulia and Solon, Mikhail",
    title = "{Gravitational Wave Scattering via the Born Series: Scalar Tidal Matching to $O(G^7)$ and Beyond}",
    eprint = "2503.13593",
    archivePrefix = "arXiv",
    primaryClass = "hep-th",
    doi = "10.1103/qd3c-nfz6",
    journal = "Phys. Rev. Lett.",
    volume = "135",
    number = "19",
    pages = "191601",
    year = "2025"
}

@article{Cheung:2018wkq,
    author = "Cheung, Clifford and Rothstein, Ira Z. and Solon, Mikhail P.",
    title = "{From Scattering Amplitudes to Classical Potentials in the Post-Minkowskian Expansion}",
    eprint = "1808.02489",
    archivePrefix = "arXiv",
    primaryClass = "hep-th",
    reportNumber = "CALT-TH-2018-031",
    doi = "10.1103/PhysRevLett.121.251101",
    journal = "Phys. Rev. Lett.",
    volume = "121",
    number = "25",
    pages = "251101",
    year = "2018"
}

@article{Bern:2019nnu,
    author = "Bern, Zvi and Cheung, Clifford and Roiban, Radu and Shen, Chia-Hsien and Solon, Mikhail P. and Zeng, Mao",
    title = "{Scattering Amplitudes and the Conservative Hamiltonian for Binary Systems at Third Post-Minkowskian Order}",
    eprint = "1901.04424",
    archivePrefix = "arXiv",
    primaryClass = "hep-th",
    reportNumber = "CALT-TH 2019-002, UCLA/TEP/2019/101",
    doi = "10.1103/PhysRevLett.122.201603",
    journal = "Phys. Rev. Lett.",
    volume = "122",
    number = "20",
    pages = "201603",
    year = "2019"
}

@article{Kosower:2018adc,
    author = "Kosower, David A. and Maybee, Ben and O'Connell, Donal",
    title = "{Amplitudes, Observables, and Classical Scattering}",
    eprint = "1811.10950",
    archivePrefix = "arXiv",
    primaryClass = "hep-th",
    doi = "10.1007/JHEP02(2019)137",
    journal = "JHEP",
    volume = "2019",
    number = "02",
    pages = "137",
    year = "2019"
}

@article{Damgaard:2021ipf,
    author = "Damgaard, Poul H. and Plant{\'e}, Ludovic and Vanhove, Pierre",
    title = "{On an exponential representation of the gravitational S-matrix}",
    eprint = "2107.12891",
    archivePrefix = "arXiv",
    primaryClass = "hep-th",
    reportNumber = "IPhT-t21/037, CERN-TH-2021-111",
    doi = "10.1007/JHEP11(2021)213",
    journal = "JHEP",
    volume = "2021",
    number = "11",
    pages = "213",
    year = "2021"
}

@article{Mano:1996gn,
    author = "Mano, Shuhei and Takasugi, Eiichi",
    title = "{Analytic solutions of the Teukolsky equation and their properties}",
    eprint = "gr-qc/9611014",
    archivePrefix = "arXiv",
    reportNumber = "OU-HET-254",
    doi = "10.1143/PTP.97.213",
    journal = "Prog. Theor. Phys.",
    volume = "97",
    pages = "213--232",
    year = "1997"
}

@article{Goldberger:2005cd,
    author = "Goldberger, Walter D. and Rothstein, Ira Z.",
    title = "{Dissipative effects in the worldline approach to black hole dynamics}",
    eprint = "hep-th/0511133",
    archivePrefix = "arXiv",
    doi = "10.1103/PhysRevD.73.104030",
    journal = "Phys. Rev. D",
    volume = "73",
    pages = "104030",
    year = "2006"
}

@article{Kalin:2020mvi,
    author = {K{\"a}lin, Gregor and Porto, Rafael A.},
    title = "{Post-{M}inkowskian Effective Field Theory for Conservative Binary Dynamics}",
    eprint = "2006.01184",
    archivePrefix = "arXiv",
    primaryClass = "hep-th",
    reportNumber = "DESY20-077, SLAC-PUB-17529",
    doi = "10.1007/JHEP11(2020)106",
    journal = "JHEP",
    volume = "2020",
    number = "11",
    pages = "106",
    year = "2020"
}

@article{Damgaard:2023ttc,
  author        = {Damgaard, Poul H. and Hansen, Elias Roos and Plant\'e, Ludovic and Vanhove, Pierre},
  title         = {{Classical observables from the exponential representation of the gravitational S-matrix}},
  eprint        = {2307.04746},
  archiveprefix = {arXiv},
  primaryclass  = {hep-th},
  reportnumber  = {CERN-TH-2023-135, IPhT-T23/041, LAPTh-029/23},
  doi           = {10.1007/JHEP09(2023)183},
  journal       = {JHEP},
  volume        = "2023",
    number = "09",
  pages         = {183},
  year          = {2023}
}

@article{Akpinar:2025byi,
    author = "Akpinar, Dogan",
    title = "{Scattering gravitons off general spinning compact objects to $O(G^2S^4)$}",
    eprint = "2511.10280",
    archivePrefix = "arXiv",
    primaryClass = "hep-th",
    doi = "10.1103/1zs7-kj4f",
    journal = "Phys. Rev. D",
    volume = "113",
    number = "4",
    pages = "045003",
    year = "2026"
}

@article{Kim:2025gis,
    author = "Kim, Jung-Wook and Patil, Raj and Scheopner, Trevor and Steinhoff, Jan",
    title = "{Magnusian: relating the eikonal phase, the on-shell action, and the scattering generator}",
    eprint = "2511.05649",
    archivePrefix = "arXiv",
    primaryClass = "hep-th",
    reportNumber = "CERN-TH-2025-226, HU-EP-25/37-RTG",
    doi = "10.1007/JHEP03(2026)241",
    journal = "JHEP",
    volume = "2026",
    number = "03",
    pages = "241",
    year = "2026"
}

@article{DiVecchia:2023frv,
    author = "Di Vecchia, Paolo and Heissenberg, Carlo and Russo, Rodolfo and Veneziano, Gabriele",
    title = "{The gravitational eikonal: From particle, string and brane collisions to black-hole encounters}",
    eprint = "2306.16488",
    archivePrefix = "arXiv",
    primaryClass = "hep-th",
    reportNumber = "CERN-TH-2023-108, NORDITA 2023-026, QMUL-PH-23-09, UUITP-14/23",
    doi = "10.1016/j.physrep.2024.06.002",
    journal = "Phys. Rept.",
    volume = "1083",
    pages = "1--169",
    year = "2024"
}

@article{Remiddi:1999ew,
    author = "Remiddi, E. and Vermaseren, J. A. M.",
    title = "{Harmonic polylogarithms}",
    eprint = "hep-ph/9905237",
    archivePrefix = "arXiv",
    reportNumber = "NIKHEF-99-005, TTP-99-08",
    doi = "10.1142/S0217751X00000367",
    journal = "Int. J. Mod. Phys. A",
    volume = "15",
    pages = "725--754",
    year = "2000"
}

@article{Brandhuber:2025igz,
    author = "Brandhuber, Andreas and Brown, Graham R. and Pichini, Paolo and Travaglini, Gabriele and Vives Matasan, Pablo",
    title = "{The Magnus expansion in relativistic quantum field theory}",
    eprint = "2512.05017",
    archivePrefix = "arXiv",
    primaryClass = "hep-th",
    reportNumber = "QMUL-PH-25-27",
    doi = "10.1007/JHEP07(2026)151",
    journal = "JHEP",
    volume = "2026",
    number = "07",
    pages = "151",
    year = "2026"
}

@article{Brunello:2026rdk,
    author = "Brunello, Giacomo and Meo, Mario and Smith, Sid",
    title = "{Gravitational Compton scattering at the fourth post-Minkowskian order}",
    eprint = "2606.28239",
    archivePrefix = "arXiv",
    primaryClass = "hep-th",
    doi = "10.1103/nbxl-68tz",
    journal = "Phys. Rev. D",
    volume = "114",
    number = "8",
    pages = "085022",
    year = "2026"
}

@article{Page:1976df,
  author  = {Page, Don N.},
  title   = {Particle Emission Rates from a Black Hole: Massless Particles from an Uncharged, Nonrotating Hole},
  journal = {Phys. Rev. D}, volume = {13}, pages = {198--206}, year = {1976},
  doi     = {10.1103/PhysRevD.13.198}}

@article{Damour:2009vw,
  author  = {Damour, Thibault and Nagar, Alessandro},
  title   = {Relativistic tidal properties of neutron stars},
  journal = {Phys. Rev. D}, volume = {80}, pages = {084035}, year = {2009},
  eprint  = {0906.0096}, archivePrefix = {arXiv},
  primaryClass = {gr-qc},
  doi = {10.1103/PhysRevD.80.084035}}

@article{Binnington:2009bb,
  author  = {Binnington, Taylor and Poisson, Eric},
  title   = {Relativistic theory of tidal {L}ove numbers},
  journal = {Phys. Rev. D}, volume = {80}, pages = {084018}, year = {2009},
  eprint  = {0906.1366}, archivePrefix = {arXiv}, primaryClass = {gr-qc},
  doi = {10.1103/PhysRevD.80.084018}}

@article{Charalambous:2021mea,
  author  = {Charalambous, Panagiotis and Dubovsky, Sergei and Ivanov, Mikhail M.},
  title   = {Hidden Symmetry of Vanishing {L}ove Numbers},
  journal = {Phys. Rev. Lett.}, volume = {127}, number = {10}, pages = {101101}, year = {2021},
  eprint  = {2103.01234}, archivePrefix = {arXiv}, primaryClass = {hep-th},
  doi = {10.1103/PhysRevLett.127.101101}}

@misc{Bautista:2026fcp,
    author = "Bautista, Yilber Fabian and Driesse, Mathias and Haddad, Kays and Jakobsen, Gustav Uhre",
    title = "{Gravitational wave scattering at $\mathcal{O}(G^4)$: Murua construction and elliptics}",
    eprint = "2606.27544",
    archivePrefix = "arXiv",
    primaryClass = "hep-th",
    reportNumber = "HU-EP-26/19",
    month = "6",
    year = "2026"
}

@book{Futterman:1988ni,
  author    = {Futterman, J. A. H. and Handler, F. A. and Matzner, R. A.},
  title     = {Scattering from Black Holes},
  publisher = {Cambridge University Press},
  address   = {Cambridge},
  year      = {1988},
  doi       = {10.1017/CBO9780511735196}
}

@article{Dolan:2008kf,
  author  = {Dolan, Sam R.},
  title   = {Scattering and Absorption of Gravitational Plane Waves by Rotating Black Holes},
  journal = {Class. Quant. Grav.},
  volume  = {25},
  pages   = {235002},
  year    = {2008},
  eprint  = {0801.3805},
  archivePrefix = {arXiv},
  primaryClass  = {gr-qc},
  doi     = {10.1088/0264-9381/25/23/235002}
}

@article{Watson1918,
  author  = {Watson, G. N.},
  title   = {The diffraction of electric waves by the Earth},
  journal = {Proc. R. Soc. Lond. A},
  volume  = {95},
  pages   = {83},
  year    = {1918},
  doi     = {10.1098/rspa.1918.0050}
}

@article{AnderssonThylwe1994,
  author  = {Andersson, Nils and Thylwe, Karl-Erik},
  title   = {Complex angular momentum approach to black hole scattering},
  journal = {Class. Quant. Grav.},
  volume  = {11},
  pages   = {2991--3001},
  year    = {1994},
  doi     = {10.1088/0264-9381/11/12/016}
}

@article{Regge1959,
  author  = {Regge, Tullio},
  title   = {Introduction to complex orbital momenta},
  journal = {Nuovo Cim.},
  volume  = {14},
  pages   = {951},
  year    = {1959},
  doi     = {10.1007/BF02728177}
}

@article{Hadamard1893,
  author  = {Hadamard, Jacques},
  title   = {{\'E}tude sur les propri{\'e}t{\'e}s des fonctions enti{\`e}res et en particulier d'une fonction consid{\'e}r{\'e}e par {R}iemann},
  journal = {J. Math. Pures Appl. (4)},
  volume  = {9},
  pages   = {171--215},
  year    = {1893},
  url     = {http://www.numdam.org/item/JMPA_1893_4_9__171_0/}
}

@misc{IvanovLiParraMartinezZhou2026,
  author        = {Ivanov, Mikhail M. and Li, Yue-Zhou and Parra-Martinez, Julio and Zhou, Zihan},
  title         = {Gravitational {R}aman Scattering: a Systematic Toolkit for Tidal Effects in General Relativity},
  year          = {2026},
  eprint        = {2602.06951},
  archivePrefix = {arXiv},
  primaryClass  = {hep-th}
}

@article{Folacci:2019vtt,
    author = "Folacci, Antoine and Ould El Hadj, Mohamed",
    title = "{Regge pole description of scattering of gravitational waves by a Schwarzschild black hole}",
    eprint = "1906.01441",
    archivePrefix = "arXiv",
    primaryClass = "gr-qc",
    doi = "10.1103/PhysRevD.100.064009",
    journal = "Phys. Rev. D",
    volume = "100",
    number = "6",
    pages = "064009",
    year = "2019"
}

@article{Vishveshwara:1970zz,
    author = "Vishveshwara, C. V.",
    title = "{Scattering of Gravitational Radiation by a Schwarzschild Black-hole}",
    doi = "10.1038/227936a0",
    journal = "Nature",
    volume = "227",
    pages = "936--938",
    year = "1970"
}

@article{Press:1971wr,
    author = "Press, William H.",
    title = "{Long Wave Trains of Gravitational Waves from a Vibrating Black Hole}",
    reportNumber = "OAP-262",
    doi = "10.1086/180849",
    journal = "Astrophys. J. Lett.",
    volume = "170",
    pages = "L105--L108",
    year = "1971"
}

@article{Chandrasekhar:1975zza,
    author = "Chandrasekhar, S. and Detweiler, Steven L.",
    title = "{The quasi-normal modes of the Schwarzschild black hole}",
    doi = "10.1098/rspa.1975.0112",
    journal = "Proc. Roy. Soc. Lond. A",
    volume = "344",
    pages = "441--452",
    year = "1975"
}

@article{Leaver:1985ax,
    author = "Leaver, E. W.",
    title = "{An Analytic representation for the quasi normal modes of Kerr black holes}",
    doi = "10.1098/rspa.1985.0119",
    journal = "Proc. Roy. Soc. Lond. A",
    volume = "402",
    pages = "285--298",
    year = "1985"
}

@article{Kokkotas:1999bd,
    author = "Kokkotas, Kostas D. and Schmidt, Bernd G.",
    title = "{Quasinormal modes of stars and black holes}",
    eprint = "gr-qc/9909058",
    archivePrefix = "arXiv",
    doi = "10.12942/lrr-1999-2",
    journal = "Living Rev. Rel.",
    volume = "2",
    pages = "2",
    year = "1999"
}

@article{Berti:2009kk,
    author = "Berti, Emanuele and Cardoso, Vitor and Starinets, Andrei O.",
    title = "{Quasinormal modes of black holes and black branes}",
    eprint = "0905.2975",
    archivePrefix = "arXiv",
    primaryClass = "gr-qc",
    doi = "10.1088/0264-9381/26/16/163001",
    journal = "Class. Quant. Grav.",
    volume = "26",
    pages = "163001",
    year = "2009"
}

@article{Konoplya:2011qq,
    author = "Konoplya, R. A. and Zhidenko, A.",
    title = "{Quasinormal modes of black holes: From astrophysics to string theory}",
    eprint = "1102.4014",
    archivePrefix = "arXiv",
    primaryClass = "gr-qc",
    doi = "10.1103/RevModPhys.83.793",
    journal = "Rev. Mod. Phys.",
    volume = "83",
    pages = "793--836",
    year = "2011"
}

@article{Cardoso:2008bp,
    author = "Cardoso, Vitor and Miranda, Alex S. and Berti, Emanuele and Witek, Helvi and Zanchin, Vilson T.",
    title = "{Geodesic stability, Lyapunov exponents and quasinormal modes}",
    eprint = "0812.1806",
    archivePrefix = "arXiv",
    primaryClass = "hep-th",
    doi = "10.1103/PhysRevD.79.064016",
    journal = "Phys. Rev. D",
    volume = "79",
    number = "6",
    pages = "064016",
    year = "2009"
}

@article{Decanini:2010fz,
    author = "Decanini, Yves and Folacci, Antoine and Raffaelli, Bernard",
    title = "{Unstable circular null geodesics of static spherically symmetric black holes, Regge poles and quasinormal frequencies}",
    eprint = "1002.0121",
    archivePrefix = "arXiv",
    primaryClass = "gr-qc",
    doi = "10.1103/PhysRevD.81.104039",
    journal = "Phys. Rev. D",
    volume = "81",
    pages = "104039",
    year = "2010"
}

@article{Bautista:2021wfy,
    author = "Bautista, Yilber Fabian and Guevara, Alfredo and Kavanagh, Chris and Vines, Justin",
    title = "{Scattering in black hole backgrounds and higher-spin amplitudes. Part I}",
    eprint = "2107.10179",
    archivePrefix = "arXiv",
    primaryClass = "hep-th",
    doi = "10.1007/JHEP03(2023)136",
    journal = "JHEP",
    volume = "2023",
    number = "03",
    pages = "136",
    year = "2023"
}

@article{Bautista:2022wjf,
    author = "Bautista, Yilber Fabian and Guevara, Alfredo and Kavanagh, Chris and Vines, Justin",
    title = "{Scattering in black hole backgrounds and higher-spin amplitudes. Part II}",
    eprint = "2212.07965",
    archivePrefix = "arXiv",
    primaryClass = "hep-th",
    doi = "10.1007/JHEP05(2023)211",
    journal = "JHEP",
    volume = "2023",
    number = "05",
    pages = "211",
    year = "2023"
}

@article{Saketh:2022wap,
    author = "Saketh, M. V. S. and Vines, Justin",
    title = "{Scattering of gravitational waves off spinning compact objects with an effective worldline theory}",
    eprint = "2208.03170",
    archivePrefix = "arXiv",
    primaryClass = "gr-qc",
    doi = "10.1103/PhysRevD.106.124026",
    journal = "Phys. Rev. D",
    volume = "106",
    number = "12",
    pages = "124026",
    year = "2022"
}

@misc{Brunello:2026lzf,
    author = "Brunello, Giacomo and Meo, Mario and Smith, Sid",
    title = "{Gravitational Compton scattering at the fifth post-Minkowskian order}",
    eprint = "2608.17946",
    archivePrefix = "arXiv",
    primaryClass = "hep-th",
    month = "8",
    year = "2026"
}

@misc{Correia:2026utp,
    author = "Correia, Miguel and Isabella, Giulia and Wolz, Anna M.",
    title = "{Gravitational Compton Amplitude to All Orders in Perturbation Theory}",
    eprint = "2608.26284",
    archivePrefix = "arXiv",
    primaryClass = "hep-th",
    month = "8",
    year = "2026"
}

@article{Mano:1996mf,
    author = "Mano, Shuhei and Suzuki, Hisao and Takasugi, Eiichi",
    title = "{Analytic solutions of the Regge-Wheeler equation and the post-Minkowskian expansion}",
    eprint = "gr-qc/9605057",
    archivePrefix = "arXiv",
    reportNumber = "OU-HET-246",
    doi = "10.1143/PTP.96.549",
    journal = "Prog. Theor. Phys.",
    volume = "96",
    pages = "549--566",
    year = "1996"
}

@article{Sasaki:2003xr,
    author = "Sasaki, Misao and Tagoshi, Hideyuki",
    title = "{Analytic black hole perturbation approach to gravitational radiation}",
    eprint = "gr-qc/0306120",
    archivePrefix = "arXiv",
    doi = "10.12942/lrr-2003-6",
    journal = "Living Rev. Rel.",
    volume = "6",
    pages = "6",
    year = "2003"
}

@article{Aminov:2020yma,
    author = "Aminov, Gleb and Grassi, Alba and Hatsuda, Yasuyuki",
    title = "{Black Hole Quasinormal Modes and Seiberg{\textendash}Witten Theory}",
    eprint = "2006.06111",
    archivePrefix = "arXiv",
    primaryClass = "hep-th",
    reportNumber = "RUP-20-18",
    doi = "10.1007/s00023-021-01137-x",
    journal = "Annales Henri Poincare",
    volume = "23",
    number = "6",
    pages = "1951--1977",
    year = "2022"
}

@article{Bonelli:2021uvf,
    author = "Bonelli, Giulio and Iossa, Cristoforo and Lichtig, Daniel Panea and Tanzini, Alessandro",
    title = "{Exact solution of Kerr black hole perturbations via CFT2 and instanton counting: Greybody factor, quasinormal modes, and Love numbers}",
    eprint = "2105.04483",
    archivePrefix = "arXiv",
    primaryClass = "hep-th",
    doi = "10.1103/PhysRevD.105.044047",
    journal = "Phys. Rev. D",
    volume = "105",
    number = "4",
    pages = "044047",
    year = "2022"
}

@article{Bautista:2023sdf,
    author = "Bautista, Yilber Fabian and Bonelli, Giulio and Iossa, Cristoforo and Tanzini, Alessandro and Zhou, Zihan",
    title = "{Black hole perturbation theory meets CFT2: Kerr-Compton amplitudes from Nekrasov-Shatashvili functions}",
    eprint = "2312.05965",
    archivePrefix = "arXiv",
    primaryClass = "hep-th",
    doi = "10.1103/PhysRevD.109.084071",
    journal = "Phys. Rev. D",
    volume = "109",
    number = "8",
    pages = "084071",
    year = "2024"
}

@article{Chandrasekhar:1984mgh,
    author = "Chandrasekhar, Subrahmanyan",
    title = "{On algebraically special perturbations of black holes}",
    doi = "10.1098/rspa.1984.0021",
    journal = "Proc. Roy. Soc. Lond. A",
    volume = "392",
    number = "1802",
    pages = "1--13",
    year = "1984"
}

@book{Chandrasekhar:1985kt,
    author = "Chandrasekhar, Subrahmanyan",
    title = "{The Mathematical Theory of Black Holes}",
    publisher = "Oxford University Press",
    address = "Oxford",
    isbn = "978-0-19-850370-5",
    year = "1983"
}

@article{Decanini:2002ha,
    author = "Decanini, Yves and Folacci, Antoine and Jensen, Bruce",
    title = "{Complex angular momentum in black hole physics and the quasinormal modes}",
    eprint = "gr-qc/0212093",
    archivePrefix = "arXiv",
    doi = "10.1103/PhysRevD.67.124017",
    journal = "Phys. Rev. D",
    volume = "67",
    pages = "124017",
    year = "2003"
}

@article{Dolan:2009nk,
    author = "Dolan, Sam R. and Ottewill, Adrian C.",
    editor = "Uranga, A. M.",
    title = "{On an Expansion Method for Black Hole Quasinormal Modes and Regge Poles}",
    eprint = "0908.0329",
    archivePrefix = "arXiv",
    primaryClass = "gr-qc",
    doi = "10.1088/0264-9381/26/22/225003",
    journal = "Class. Quant. Grav.",
    volume = "26",
    pages = "225003",
    year = "2009"
}

@article{Dolan:2007ut,
    author = "Dolan, Sam R.",
    title = "{Scattering of long-wavelength gravitational waves}",
    eprint = "0710.4252",
    archivePrefix = "arXiv",
    primaryClass = "gr-qc",
    doi = "10.1103/PhysRevD.77.044004",
    journal = "Phys. Rev. D",
    volume = "77",
    pages = "044004",
    year = "2008"
}

@article{Solon:2026ubm,
    author = "Solon, Mikhail P.",
    title = "{Universal Closed Form for Dynamical Love Numbers of Black Holes}",
    eprint = "2606.19281",
    archivePrefix = "arXiv",
    primaryClass = "hep-th",
    doi = "10.1103/vhwf-vg84",
    journal = "Phys. Rev. Lett.",
    volume = "137",
    number = "16",
    pages = "161401",
    year = "2026"
}

@article{Goebel1972,
    author = "Goebel, C. J.",
    title = "{Comments on the ``vibrations'' of a black hole}",
    journal = "Astrophys. J. Lett.",
    volume = "172",
    pages = "L95",
    year = "1972",
    url = "https://ui.adsabs.harvard.edu/abs/1972ApJ...172L..95G"
}

@article{Couch:1973zc,
    author = "Couch, W. E. and Newman, E. T.",
    title = "{Algebraically special perturbations of the {S}chwarzschild metric}",
    doi = "10.1063/1.1666311",
    journal = "J. Math. Phys.",
    volume = "14",
    pages = "285--286",
    year = "1973"
}

@article{Adams:2017ejb,
    author = "Adams, Luise and Weinzierl, Stefan",
    title = "{Feynman integrals and iterated integrals of modular forms}",
    eprint = "1704.08895",
    archivePrefix = "arXiv",
    primaryClass = "hep-ph",
    doi = "10.4310/CNTP.2018.v12.n2.a1",
    journal = "Commun. Num. Theor. Phys.",
    volume = "12",
    pages = "193--251",
    year = "2018"
}

@article{Porto:2016pyg,
    author = "Porto, Rafael A.",
    title = "{The effective field theorist's approach to gravitational dynamics}",
    eprint = "1601.04914",
    archivePrefix = "arXiv",
    primaryClass = "hep-th",
    doi = "10.1016/j.physrep.2016.04.003",
    journal = "Phys. Rept.",
    volume = "633",
    pages = "1--104",
    year = "2016"
}

@article{Porto:2016zng,
    author = "Porto, Rafael A.",
    title = "{The Tune of Love and the Nature(ness) of Spacetime}",
    eprint = "1606.08895",
    archivePrefix = "arXiv",
    primaryClass = "gr-qc",
    doi = "10.1002/prop.201600064",
    journal = "Fortsch. Phys.",
    volume = "64",
    number = "10",
    pages = "723--729",
    year = "2016"
}

@article{Porto:2007qi,
    author = "Porto, Rafael A.",
    title = "{Absorption effects due to spin in the worldline approach to black hole dynamics}",
    eprint = "0710.5150",
    archivePrefix = "arXiv",
    primaryClass = "hep-th",
    doi = "10.1103/PhysRevD.77.064026",
    journal = "Phys. Rev. D",
    volume = "77",
    pages = "064026",
    year = "2008"
}

@article{Kol:2011vg,
    author = "Kol, Barak and Smolkin, Michael",
    title = "{Black hole stereotyping: Induced gravito-static polarization}",
    eprint = "1110.3764",
    archivePrefix = "arXiv",
    primaryClass = "hep-th",
    doi = "10.1007/JHEP02(2012)010",
    journal = "JHEP",
    volume = "2012",
    number = "02",
    pages = "010",
    year = "2012"
}

@article{Hui:2020xxx,
    author = "Hui, Lam and Joyce, Austin and Penco, Riccardo and Santoni, Luca and Solomon, Adam R.",
    title = "{Static response and Love numbers of Schwarzschild black holes}",
    eprint = "2010.00593",
    archivePrefix = "arXiv",
    primaryClass = "hep-th",
    doi = "10.1088/1475-7516/2021/04/052",
    journal = "JCAP",
    volume = "2021",
    number = "04",
    pages = "052",
    year = "2021"
}

@article{Chia:2020yla,
    author = "Chia, Horng Sheng",
    title = "{Tidal deformation and dissipation of rotating black holes}",
    eprint = "2010.07300",
    archivePrefix = "arXiv",
    primaryClass = "gr-qc",
    doi = "10.1103/PhysRevD.104.024013",
    journal = "Phys. Rev. D",
    volume = "104",
    number = "2",
    pages = "024013",
    year = "2021"
}

@article{Ivanov:2022hlo,
    author = "Ivanov, Mikhail M. and Zhou, Zihan",
    title = "{Revisiting the matching of black hole tidal responses: A systematic study of relativistic and logarithmic corrections}",
    eprint = "2208.08459",
    archivePrefix = "arXiv",
    primaryClass = "hep-th",
    doi = "10.1103/PhysRevD.107.084030",
    journal = "Phys. Rev. D",
    volume = "107",
    number = "8",
    pages = "084030",
    year = "2023"
}

@article{Combaluzier--Szteinsznaider:2025eoc,
    author = "Combaluzier--Szteinsznaider, Oscar and Glazer, Daniel and Joyce, Austin and Rodriguez, Maria J. and Santoni, Luca",
    title = "{Dynamical tidal response of Schwarzschild black holes}",
    eprint = "2511.02372",
    archivePrefix = "arXiv",
    primaryClass = "gr-qc",
    doi = "10.1007/JHEP06(2026)032",
    journal = "JHEP",
    volume = "2026",
    number = "06",
    pages = "032",
    year = "2026"
}

@article{Kosmopoulos:2025rfj,
    author = "Kosmopoulos, Dimitrios and Perrone, Davide and Solon, Mikhail",
    title = "{Dynamical Love Numbers for Black Holes and Beyond from Shell Effective Field Theory}",
    eprint = "2512.04002",
    archivePrefix = "arXiv",
    primaryClass = "hep-th",
    reportNumber = "CERN-TH-2025-247, CERN-TH-2025-247",
    doi = "10.1103/mtqm-xz2k",
    journal = "Phys. Rev. Lett.",
    volume = "136",
    number = "21",
    pages = "211401",
    year = "2026"
}

@article{Ivanov:2025ozg,
    author = "Ivanov, Mikhail M. and Li, Yue-Zhou and Parra-Martinez, Julio and Zhou, Zihan",
    title = "{Resummation of Universal Tails in Gravitational Waveforms}",
    eprint = "2504.07862",
    archivePrefix = "arXiv",
    primaryClass = "hep-th",
    reportNumber = "MIT-CTP/5863",
    doi = "10.1103/jzd1-qzkt",
    journal = "Phys. Rev. Lett.",
    volume = "135",
    number = "14",
    pages = "141401",
    year = "2025"
}

@misc{Chang:2026eti,
    author = "Chang, Chih-Hao and Shen, Chia-Hsien and Zhou, Zihan",
    title = "{Gravitational Sommerfeld Effects: Formalism, Renormalization, and Perturbation to $\mathcal{O}(G^{10})$}",
    eprint = "2604.14112",
    archivePrefix = "arXiv",
    primaryClass = "hep-th",
    month = "4",
    year = "2026"
}

@article{Aminov:2024mul,
    author = "Aminov, Gleb and Arnaudo, Paolo",
    title = "{Black hole scattering amplitudes via analytic small-frequency expansion and monodromy}",
    eprint = "2409.06681",
    archivePrefix = "arXiv",
    primaryClass = "hep-th",
    doi = "10.1007/JHEP03(2025)115",
    journal = "JHEP",
    volume = "2025",
    number = "03",
    pages = "115",
    year = "2025"
}

@book{Titchmarsh1939,
  author    = {Titchmarsh, E. C.},
  title     = {The Theory of Functions},
  edition   = {2nd},
  publisher = {Oxford University Press},
  address   = {Oxford},
  year      = {1939}
}

@book{Erdelyi1953,
  author    = {Erd{\'e}lyi, A. and Magnus, W. and Oberhettinger, F. and Tricomi, F. G.},
  title     = {Higher Transcendental Functions},
  volume    = {II},
  publisher = {McGraw-Hill},
  address   = {New York},
  year      = {1953},
  pages = {172.}
}

@incollection{Zagier2008,
    author = "Zagier, Don",
    title = "{Elliptic Modular Forms and Their Applications}",
    booktitle = "{The 1-2-3 of Modular Forms}",
    series = "Universitext",
    publisher = "Springer",
    address = "Berlin, Heidelberg",
    pages = "1--103",
    year = "2008",
    doi = "10.1007/978-3-540-74119-0_1"
}

@article{Chiodaroli:2021eug,
    author = "Chiodaroli, Marco and Johansson, Henrik and Pichini, Paolo",
    title = "{Compton black-hole scattering for s {\ensuremath{\leq}} 5/2}",
    eprint = "2107.14779",
    archivePrefix = "arXiv",
    primaryClass = "hep-th",
    reportNumber = "UUITP-34/21, NORDITA 2021-013",
    doi = "10.1007/JHEP02(2022)156",
    journal = "JHEP",
    volume = "2022",
    number = "02",
    pages = "156",
    year = "2022"
}

@article{Cangemi:2022bew,
    author = "Cangemi, Lucile and Chiodaroli, Marco and Johansson, Henrik and Ochirov, Alexander and Pichini, Paolo and Skvortsov, Evgeny",
    title = "{Kerr Black Holes From Massive Higher-Spin Gauge Symmetry}",
    eprint = "2212.06120",
    archivePrefix = "arXiv",
    primaryClass = "hep-th",
    reportNumber = "NORDITA 2022-091, UUITP-57/22",
    doi = "10.1103/PhysRevLett.131.221401",
    journal = "Phys. Rev. Lett.",
    volume = "131",
    number = "22",
    pages = "221401",
    year = "2023"
}

@article{Bjerrum-Bohr:2023jau,
    author = "Bjerrum-Bohr, N. E. J. and Chen, Gang and Skowronek, Marcos",
    title = "{Classical spin gravitational Compton scattering}",
    eprint = "2302.00498",
    archivePrefix = "arXiv",
    primaryClass = "hep-th",
    doi = "10.1007/JHEP06(2023)170",
    journal = "JHEP",
    volume = "2023",
    number = "06",
    pages = "170",
    year = "2023"
}

@article{Haddad:2023ylx,
    author = "Haddad, Kays",
    title = "{Recursion in the classical limit and the neutron-star Compton amplitude}",
    eprint = "2303.02624",
    archivePrefix = "arXiv",
    primaryClass = "hep-th",
    reportNumber = "UUITP-02/23",
    doi = "10.1007/JHEP05(2023)177",
    journal = "JHEP",
    volume = "2023",
    number = "05",
    pages = "177",
    year = "2023"
}

@article{Cangemi:2023ysz,
    author = "Cangemi, Lucile and Chiodaroli, Marco and Johansson, Henrik and Ochirov, Alexander and Pichini, Paolo and Skvortsov, Evgeny",
    title = "{From higher-spin gauge interactions to Compton amplitudes for root-Kerr}",
    eprint = "2311.14668",
    archivePrefix = "arXiv",
    primaryClass = "hep-th",
    reportNumber = "UUITP-35/23",
    doi = "10.1007/JHEP09(2024)196",
    journal = "JHEP",
    volume = "2024",
    number = "09",
    pages = "196",
    year = "2024"
}

@misc{Vanhove:2026ofv,
    author = "Vanhove, Pierre",
    title = "{Horizon exchange and the universal all-spin response of Kerr}",
    eprint = "2611.05054",
    archivePrefix = "arXiv",
    primaryClass = "hep-th",
    month = "11",
    year = "2026"
}

@book{Bender:1999box,
    author = "Bender, Carl M. and Orszag, Steven A.",
    title = "{Advanced Mathematical Methods for Scientists and Engineers I}",
    doi = "10.1007/978-1-4757-3069-2",
    publisher = "Springer",
    year = "1999"
}

@article{Starobinsky:1973churilov,
    author = "Starobinsky, A. A. and Churilov, S. M.",
    title = "{Amplification of electromagnetic and gravitational waves scattered by a rotating black hole}",
    journal = "Sov. Phys. JETP",
    volume = "38",
    pages = "1",
    year = "1974",
    url = "https://ns.jetp.ras.ru/cgi-bin/e/index/e/38/1/p1?a=list"
}

@article{Chandrasekhar:1975duality,
    author = "Chandrasekhar, S.",
    title = "{On the equations governing the perturbations of the Schwarzschild black hole}",
    doi = "10.1098/rspa.1975.0066",
    journal = "Proc. Roy. Soc. Lond. A",
    volume = "343",
    pages = "289--298",
    year = "1975"
}

@misc{Trestini:2026wxp,
    author = "Trestini, David and Gonzo, Riccardo and Leather, Benjamin",
    title = "{Towards ultrarelativistic scattering near the light ring: asymptotic divergence of gravitational-wave fluxes}",
    eprint = "2610.20708",
    archivePrefix = "arXiv",
    primaryClass = "gr-qc",
    month = "10",
    year = "2026"
}

@misc{Bautista:2026iji,
    author = "Bautista, Yilber Fabian and Driesse, Mathias and Haddad, Kays and Jakobsen, Gustav Uhre",
    title = "{A Kerr-black-hole worldline action to $\mathcal{O}(G^5)$}",
    eprint = "2611.31377",
    archivePrefix = "arXiv",
    primaryClass = "hep-th",
    month = "11",
    year = "2026"
}

@misc{Brunello:2026git,
    author = "Brunello, Giacomo and Juliano, Leonardo and Meo, Mario",
    title = "{compton\_resummation}",
    howpublished = {\url{https://github.com/GiacomoBrunello/Compton_resummation_schwarzschild}},
    year = "2026"
}

\clearpage
\onecolumngrid
\makeatletter\expandafter\let\csname combine@insert@1\endcsname\combine@insert@@ne\let\set@footnotewidth\set@footnotewidth@one\makeatother
\appendix
\numberwithin{equation}{section}

\clearpage
\onecolumngrid

\section{Partial waves and Abel summation} \label{app:abel}
The weights grow as $\wpp\sim\ell^{1/2}$ and the phase as $\log\ell$, so the sum for $\Ncal_{++}$ does not converge. It is defined by Abel summation,
\begin{equation}
\mathrm{Reg}\sum_{\ell\ge2}a_\ell=\lim_{Z\to1^-}\sum_{\ell\ge2}a_\ell\,Z^{\ell-2} \, .
    \label{eq:abeldef}
\end{equation}
A simple example of Abel summation is Grandi's series, whose partial sums alternate between $1$ and $0$:
\begin{equation}
    \sum_{n\ge0}(-1)^nZ^n=\frac1{1+Z}\;\xrightarrow{\ Z\to1^-\ }\;\frac12 \, .
    \label{eq:grandi}
\end{equation}
Another example, for $0<\theta<2\pi$, is
\begin{equation}
    1+2\sum_{n\ge1}\cos n\theta\,Z^n=\frac{1-Z^2}{1-2Z\cos\theta+Z^2}\;\xrightarrow{\ Z\to1^-\ }\;0 \, ,
    \label{eq:abelexample}
\end{equation}
while at $\theta=0$ the same expression is $(1+Z)/(1-Z)$, which diverges: the divergent series is $2\pi\delta(\theta)$, and Abel summation gives its value where it is an ordinary function. The helicity-preserving sum behaves in the same way: its divergence is concentrated in the forward direction.

The generating function of the weights follows from that of the Jacobi polynomials~\cite{Erdelyi1953}, $\sum_{m\ge0}P^{(0,4)}_m(\cos\theta)\,Z^m=16/R(1+Z+R)^4$, with $R$ of Eq.~\eqref{eq:Gmellin}. Since $(2\ell+1)Z^{\ell-2}=(2Z\partial_Z+5)Z^{\ell-2}$,
\begin{equation}
    W(Z,x)=\sum_{\ell\ge2}\wpp Z^{\ell-2}=\bigl(2Z\partial_Z+5\bigr)\frac{16}{R\,(1+Z+R)^4} \, ,
    \label{eq:Wgen}
\end{equation}
which is regular at $Z=1$ for $\theta>0$. Hence
\begin{equation}
    \textstyle\sum_\ell\wpp=W(1,x)=0  \, ,\qquad \sum_\ell\wpp\,\lambda=\partial_ZW(1,x)=-\dfrac{1+4x}{4x^3(1+x)^4} \, .
    \label{eq:abelsums}
\end{equation}
An $\ell$-independent phase therefore drops out at every nonzero angle. The flip sum converges, since $\wpm\sim\ell^{1/2}$ while $\arctan(\omega/\kappa_\ell)\sim\ell^{-4}$.

The resolvent $G$ of Eq.~\eqref{eq:Kpm} is a divergent sum as well, $\wpp[\ell']/(\ell'-\ell)\sim\ell'^{-1/2}$, and is defined in the same way.
For $\Ree\ell<2$, $1/(\ell'-\ell)=\int_0^1\dd Z\,Z^{\ell'-\ell-1}$ for every $\ell'\ge2$, and with the Abel factor $\rho^{\ell'-2}$, $\rho<1$, the sum and the integral can be exchanged:
\begin{equation}
    \sum_{\ell'\ge2}\frac{\wpp[\ell']\,\rho^{\ell'-2}}{\ell'-\ell}=\int_0^1\!\dd Z\,Z^{1-\ell}\,W(\rho Z,x)\;\xrightarrow{\ \rho\to1^-\ }\;\int_0^1\!\dd Z\,Z^{1-\ell}\,W(Z,x) \, ,
    \label{eq:Gabel}
\end{equation}
since $W(\rho Z,x)$ stays bounded for $0\le Z\le1$ when $\theta>0$.
This is Eq.~\eqref{eq:Gmellin}, valid for $\Ree\ell<2$, where the integral converges at $Z=0$; elsewhere $G$ is its analytic continuation, with simple poles at $\ell=2,3,\dots$.
\section{The spectral formula} \label{app:spectral}
In this appendix we derive Eq.~\eqref{eq:master}. 
\paragraph*{The phase as a sum over the spectrum.}\label{app:tools} At fixed real $\omega$ the amplitudes $A^{\rm O,in}$ and $A^{\rm O,out}$ are entire functions of $\lambda^2$, since the radial equation depends polynomially on $\ell(\ell+1)=\lambda^2-\frac14$ and both boundary conditions, at the horizon and at infinity, are independent of $\lambda$. At large $|\lambda|$ the centrifugal term dominates the potential, and they grow as Bessel functions of large order, like $\Gamma(|\lambda|)$. The rest of the potential is independent of $\lambda$ and integrable in $r_*$, and changes them by a bounded factor. They are therefore bounded by $e^{C|\lambda|\log|\lambda|}$, so their order in $\lambda^2$ is $\frac12$, and the product below carries no exponential prefactor. Hadamard's theorem~\cite{Hadamard1893,Titchmarsh1939} then states that an entire function $f(z)$ of order below one is the product over its zeros $z_k$,
\begin{equation}
    f(z)=f(0)\prod_{k}\Bigl(1-\frac{z}{z_k}\Bigr) \, .
    \label{eq:hadamard}
\end{equation}
We apply it to both amplitudes in Eq.~\eqref{eq:S}. Let $\lambda_p$ be the zeros of $A^{O,\rm in}$, the Regge poles, and $\lambda_z$ those of $A^{O,\rm out}$, the Regge zeros, and continue the flat-space factor as $(-1)^{\ell+1}=e^{\ii\pi(\lambda+\frac12)}$. 
Then
\begin{equation}
    -\ii\log S^O=\pi\lambda+\text{const}+\ii\sum_{p}\log\left(1-\frac{\lambda^2}{\lambda_p^2}\right)-\ii\sum_{z}\log\left(1-\frac{\lambda^2}{\lambda_z^2}\right) \, .
    \label{eq:logSO}
\end{equation}
The second term of Eq.~\eqref{eq:Phi} is a logarithm as well:
\begin{equation}
    \arctan\frac{\omega}{\kappa_\ell}=\frac1{2\ii}\log\frac{\kappa_\ell+\ii\omega}{\kappa_\ell-\ii\omega} \,  ,\qquad
    \kappa_\ell\pm\ii\omega=\frac{D_\ell\pm6\ii\epsilon}{12GM} \, ,\qquad D_\ell=\bigl(\lambda^2-\tfrac54\bigr)^2-1 \, .
    \label{eq:arctanlog}
\end{equation}
Since $\kappa_\ell\pm\ii\omega$ are polynomials in $\lambda^2$, this adds the four algebraically special points, with weights $-\frac12$ where $\kappa_\ell=-\ii\omega$ and $+\frac12$ where $\kappa_\ell=+\ii\omega$. At the latter, however, $A^{O,\rm out}$ itself vanishes~\cite{Couch:1973zc,Chandrasekhar:1984mgh}: by the Chandrasekhar map
\begin{equation}
    \Psi_\ell^E=\frac{1}{\kappa_\ell -\ii \omega}\left(\frac{\dd}{\dd r_*}+W_\ell\right)\Psi_\ell^O \, ,
    \label{eq:chandramap}
\end{equation}
$A^{E,\rm out}=A^{O,\rm out}(\kappa_\ell+\ii\omega)/(\kappa_\ell-\ii\omega)$ must stay finite. 
This zero adds $-1$, so all four points carry $-\frac12$, and it is not counted again among the Regge zeros. Putting together Eq.~\eqref{eq:logSO} and Eq.~\eqref{eq:arctanlog} we obtain Eq.~\eqref{eq:logs}.
No point of the spectrum lies on the real axis, so the phase is analytic there.
\paragraph*{The spectrum.}\label{app:leaver}The Regge poles and zeros are computed with Leaver's method~\cite{Leaver:1985ax}: the boundary conditions hold when a continued fraction vanishes. In units $2GM=1$, with $\chi=1$ for the poles and $\chi=0$ for the zeros,
\begin{gather}
    \chi=1:\ 0=\hat\beta_0-\cfrac{\hat\alpha_0\hat\gamma_1}{\hat\beta_1-\cfrac{\hat\alpha_1\hat\gamma_2}{\hat\beta_2-\dots}} \, ,\quad
    \chi=0:\ 0=\hat\beta_2-\cfrac{\hat\alpha_2\hat\gamma_3}{\hat\beta_3-\cfrac{\hat\alpha_3\hat\gamma_4}{\hat\beta_4-\dots}} \, ,\nonumber\\
    \hat\alpha_n=(n+1)(n+1-2\ii\epsilon) \, ,\quad \hat\gamma_n=(n-2\ii\chi\epsilon)^2-4  \, ,\quad
    \hat\beta_n=-\bigl(2n^2+2n+\lambda^2-\tfrac{13}4\bigr)+\chi\bigl(4\ii\epsilon(2n+1)+8\epsilon^2\bigr)\, ,
    \label{eq:spectrum}
\end{gather}
solved for $\lambda^2$ at fixed $\epsilon$. For the zeros $\hat\gamma_2=0$, so the fraction starts at $n=2$.
\paragraph*{Opening the contour.}The kernel~\eqref{eq:kernel} decays as $e^{-\theta|\Imm\lambda|}$ away from the real axis, so $\mathcal C$ can be opened onto the cut of each logarithm, from $\lambda'$ to $\lambda'+\ii\infty$:
\begin{equation}
    -\oint_{\mathcal C}\frac{\dd\lambda}{2\pi\ii}\,K^-_\theta\log\Bigl(1-\frac{\lambda^2}{\lambda'^2}\Bigr)
    =\int_{\lambda'}^{\lambda'+\ii\infty}\!\dd\lambda\,K^-_\theta(\lambda)  \, ,
    \label{eq:hairpinS}
\end{equation}
and the sum over the spectrum with the weights $c_{\lambda'}$ is the second term of Eq.~\eqref{eq:master}.
\section{The MST solution}\label{app:mst}
Mano, Suzuki and Takasugi (MST)~\cite{Mano:1996mf,Mano:1996vt,Sasaki:2003xr} found a series solution to the Zerilli and Regge--Wheeler equations in four spacetime dimensions, with scattering boundary conditions. This appendix summarizes the main properties of the solution.

\paragraph*{A toy model.}  We start by discussing the simple toy model of a forced oscillator. This helps clarify the renormalization of angular momentum and the appearance of band gaps. Specifically, we consider the Mathieu equation~\cite{Bender:1999box}:
\begin{equation}
    \ddot x + \omega_0^2 x =  x \,  F \cos t  , \qquad \qquad \omega_0, F \in \mathbb{R}  \qquad  \text{and} \qquad F\ll 1.
\end{equation}
Two independent solutions are $e^{\ii\nu t}p(t)$ and $e^{-\ii\nu t}p(-t)$, with $p(t+2\pi)=p(t)$. Expanding the periodic function $p$ in Fourier modes:
\begin{equation}
    x(t)=\sum_{n}c_n\,e^{\ii(\nu+n)t} \qquad \implies \qquad 
    \bigl(\omega_0^2-(\nu+n)^2\bigr)c_n=\frac F2\,\bigl(c_{n-1}+c_{n+1}\bigr) .
\end{equation}
For $F=0$ only $c_0\neq0$ and $\nu^2=\omega_0^2$, so treating $F$ as a small parameter, we get to first order in $F$: $c_{\pm1}\simeq\mp\frac F2\,c_0/(2\nu\pm1)$. Inserting those values back in the equation for $n=0$, we obtain
\begin{equation} \label{eq:MSTexample}
    \omega_0^2 = \nu^2+\frac{F^2}{2(4\nu^2-1)}+\mathcal{O}(F^4) .
\end{equation}
The second term has a pole at $\nu=\frac12$, where the modes $e^{\ii t/2}$ and $e^{-\ii t/2}$ are degenerate.
Near this point $c_0$ and $c_{-1}$ are of the same size and must be kept together; to leading order in $\omega_0-\frac12$ this gives
\begin{equation} \label{eq:mathieugap}
    \bigl(\nu-\tfrac12\bigr)^2\simeq\bigl(\omega_0^2-\tfrac14\bigr)^2-\tfrac14F^2  \implies  \nu(\omega_0) \simeq \frac14\left( 2 \pm \sqrt{(4\omega_0^2-1)^2-4F^2} \right).
\end{equation}%
It is clear that there is a band in frequency where $\nu$ is complex and one solution grows exponentially: $4\omega_0^{2} \in [1-2F, 1+2F]$. This is called \textit{band gap}. In other words, if the external force is too strong compared to the characteristic frequency, the amplitude diverges after some time. The two points $\omega_0\simeq\frac12\pm\frac12F$, are algebraic branch points of the function $\nu$ in the $\omega_0$ complex plane.
Notice that expanding $\nu$ in $F$ the gap is invisible and shows up only as poles at $\omega_0=\frac12$ of growing order: 
\begin{equation} \label{eq:mathieupoles}
    \nu(\omega_0) = \frac{1}{2} +  \frac{4\omega_0^2-1}{4} - \frac{F^2}{2(4\omega_0^2-1)} - \frac{F^4}{2(4\omega_0^2-1)^3} + \mathcal{O}(F^6) \, .
\end{equation}
The solution presents secular terms. Indeed, away from the gap, $|4\omega_0^2-1|\gg F$, Eq.~\eqref{eq:MSTexample} gives
\begin{equation}
    \nu-\omega_0=-\frac{F^2}{4\omega_0(4\omega_0^2-1)}+\mathcal{O}(F^4) \, .
\end{equation}
Since $\nu-\omega_0= \mathcal{O}(F^2)$, expanding the solution $e^{\ii\nu t}p(t)$ in $F$ at fixed $t$ gives
\begin{equation}
 e^{\ii\nu t}=e^{\ii\omega_0t}\left(1+\ii(\nu-\omega_0)\,t\right) + \mathcal{O}(F^4t^2),
\end{equation}
a series in $F^2t$, which fails for $t\gtrsim F^{-2}$.
Splitting $t=(t-\mu)+\mu$ and absorbing $e^{\ii(\nu-\omega_0)\mu}$ into the amplitude, $c_0(\mu)=c_0\,e^{\ii(\nu-\omega_0)\mu}$, the solution reads
\begin{equation}
 x(t)=c_0(\mu)\,e^{\ii\omega_0t}\,e^{\ii(\nu-\omega_0)(t-\mu)}+\mathcal{O}(F) \quad \overset{\mu = t}{\Longrightarrow}\quad x(t) = c_0(t)\, e^{\ii \omega_0 t}+\mathcal{O}(F) \, .
\end{equation}
Since $x$ does not depend on $\mu$, 
\begin{equation}
    \frac{\dd c_0}{\dd \mu}=\ii(\nu-\omega_0)\,c_0 \, ,
\end{equation}
the shift $\nu-\omega_0$ of the phase is the anomalous dimension of $c_0$, and choosing $\mu=t$ resums the powers of $F^2t$. Here $F$ and $t$ are independent, so at fixed $t$ the expansion in $F$ is a power series. This is not the case for the MST solution, as we discuss below.

\paragraph*{The MST solution.} MST match a series of hypergeometric functions near the horizon to series of Coulomb waves of index $\nu$ and $-\nu-1$ at large $r$. All series share the coefficients $a_n$, which obey 
\begin{equation}
    \alpha_na_{n+1}+\beta_na_n+\gamma_na_{n-1}=0 \, ,
\end{equation}
with
\begin{equation}
 \beta_n=k(k+1)-\ell(\ell+1)+2\epsilon^2+\frac{\epsilon^2(4+\epsilon^2)}{k(k+1)} ,\ \
 \alpha_n=-\frac{\ii\epsilon\left((k-1)^2+\epsilon^2\right)(k+1-\ii\epsilon)}{(k+1)(2k+3)} ,\ \
 \gamma_n=\frac{\ii\epsilon\left((k+2)^2+\epsilon^2\right)(k+\ii\epsilon)}{k(2k-1)} .
 \label{eq:MSTrec}
\end{equation}
and $k\equiv n+\nu$. The series solution converges only if $a_n$ is \textit{minimal} for both $n\to\pm\infty$, i.e., it decays factorially, $a_n\sim(\epsilon/2)^{|n|}/|n|!$, while every other solution of the recurrence grows as $|n|!$.
At generic $\nu$ the minimal solutions at the two ends are different sequences, and requiring them to coincide is one condition, which fixes $\nu$:
\begin{equation}
 \ell(\ell+1)=\nu(\nu+1)+2\epsilon^2+\frac{\epsilon^2(4+\epsilon^2)}{\nu(\nu+1)}
 -\cfrac{\alpha_0\gamma_1}{\beta_1-\cfrac{\alpha_1\gamma_2}{\beta_2-\dots}}
 -\cfrac{\gamma_0\alpha_{-1}}{\beta_{-1}-\cfrac{\gamma_{-1}\alpha_{-2}}{\beta_{-2}-\dots}} \, ,
 \label{eq:Jofa}
\end{equation}
which is the analogue of Eq.~\eqref{eq:MSTexample}.
Inverting,
\begin{equation}
 \nu(\ell)=\ell+\sum_{k\ge1}\nu_{2k}(\ell)\,\epsilon^{2k} ,
 \label{eq:nudef}
\end{equation}
with, for example: 
\begin{equation}
    \nu_2=-\frac{15J^2+13J+24}{2J(2\ell-1)(2\ell+1)(2\ell+3)} ,\qquad J=\ell(\ell+1) .
    \label{eq:nu2}
\end{equation}
Since Eq.~\eqref{eq:Jofa} relates $(\nu+\frac12)^2$ to $\lambda^2$, $\nu+\frac12$ is odd in $\lambda$ at every order, and so is each $\nu_{2k}$. 

\begin{figure}[h]\centering
 \includegraphics[width=0.45\textwidth]{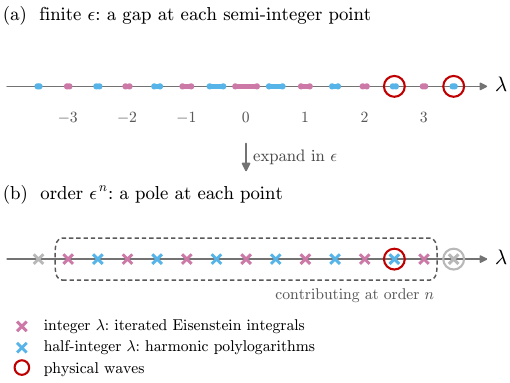}
 \caption{(a) At finite $\epsilon$ a gap opens at each integer and half-integer $\lambda$. (b) Order by order in $\epsilon$ each gap is a pole; at order $\epsilon^n$ only the poles in the box contribute.}
 \label{fig:gaps}
\end{figure}

\paragraph*{Band gaps.}The recurrence is invariant under $\nu\to\nu+1$ and $\nu\to-\nu-1$ ($a_n\to a_{-n}$), so at $\epsilon=0$ the solutions of Eq.~\eqref{eq:Jofa} are the lines $\nu+\frac12=\pm\lambda+m$, with $m$ an integer.
The branch $\nu+\frac12=\lambda$ and its partner $\nu+\frac12=-\lambda+2\lambda_0$ cross at every integer or half-integer $\lambda_0$, where $\nu+\frac12=\lambda_0$, as the Mathieu exponents $\nu$ and $1-\nu$ cross at $\nu=\frac12$.
At finite $\epsilon$ the crossing is resolved as in Eq.~\eqref{eq:mathieugap}: near $\lambda_0$,
\begin{equation}
    \bigl(\nu+\tfrac12-\lambda_0\bigr)^2\simeq(\lambda-\lambda_0)^2-g_{\lambda_0}(\epsilon) \, ,
\end{equation}
where $g_{\lambda_0}$ vanishes at $\epsilon=0$ and plays the role of $\frac14F^2$.
For example, the pole of $\nu_2$ at $\lambda=1$ gives $g_1=\frac{225}{64}\epsilon^2+\mathcal{O}(\epsilon^4)$.
When $g_{\lambda_0}>0$, as in this example for real $\epsilon$, the two branches do not cross: for $(\lambda-\lambda_0)^2<g_{\lambda_0}$ they merge into the complex-conjugate pair $\nu+\frac12=\lambda_0\pm\ii\sqrt{g_{\lambda_0}-(\lambda-\lambda_0)^2}$.
This interval is the band gap, and its edges $\lambda=\lambda_0\pm\sqrt{g_{\lambda_0}}$ are square-root branch points of $\nu$ (Fig.~\ref{fig:gaps}(a)).
The gaps widen as $\epsilon$ grows, and a physical $\lambda=\ell+\frac12$ eventually enters one: for $\ell=2$, $\nu$ decreases from $2$ and reaches the gap at $\lambda_0=2$, where $\nu=\frac32$, at the band edge $\epsilon_c$ of Sec.~\ref{sec:qnm}.
Expanding in $\epsilon$ at fixed $\lambda\neq\lambda_0$,
\begin{equation}
    \nu+\tfrac12=\lambda-\frac{g_{\lambda_0}}{2(\lambda-\lambda_0)}-\frac{g_{\lambda_0}^2}{8(\lambda-\lambda_0)^3}+\dots \, ,
\end{equation}
so at every finite order the gap is invisible and is replaced by poles at $\lambda_0$ of growing order, as in Eq.~\eqref{eq:mathieupoles}.
Moreover, the gaps cancel in the exact phase.
\paragraph*{Far zone.}The Coulomb series gives the amplitudes at infinity, and $\Phi^{\rm far}$ splits as in Eq.~\eqref{eq:farzone}, with
\begin{equation}
 \begin{gathered}
 Q=\epsilon+\arctan\frac{\omega}{\kappa_\ell}-\ii\log\frac{U}{V}+\sum_{j=1,2}\Bigl[\arctan\frac{\epsilon}{\nu+j}-\arctan\frac{\epsilon}{\nu+1-j}\Bigr] ,\\
 U=\sum_na_n\frac{(\nu-1-\ii\epsilon)_n(\nu+1-\ii\epsilon)_n}{(\nu+1+\ii\epsilon)_n(\nu+3+\ii\epsilon)_n} ,\qquad
 V=\sum_n(-1)^na_n\frac{(\nu-1-\ii\epsilon)_n}{(\nu+3+\ii\epsilon)_n} ,
 \end{gathered}
 \label{eq:Qdef}
\end{equation}
odd in $\epsilon$. So we have $Q=\sum_{k\ge0}Q_{2k+1}\epsilon^{2k+1}$, with coefficients rational in $\nu$ and even in $\lambda$.

\paragraph*{Near zone.}With bars for $\nu\to-\nu-1$, $a_n\to a_{-n}$,
\begin{equation}
 \Phi^{\rm near}_\ell=-\ii\log\frac{1+\ii\,e^{\ii\pi\nu}(\bar K/K)(\bar{\mathcal U}/\mathcal U)}{1-\ii\,e^{-\ii\pi\nu}(\bar K/K)(\bar{\mathcal V}/\mathcal V)} ,
 \label{eq:neardef}
\end{equation}
where $\mathcal U,\mathcal V$ are $U,V$ with $(z)_n\to\Gamma(z+n)$ and $K$ is the so called \textit{connection coefficient}~\cite{Mano:1996mf,Sasaki:2003xr}.

\paragraph*{The renormalization scale.} It can be shown that in the MST solution, factors of $\log 2\epsilon$ appear, in the near-zone, and are always accompanied by a $\gamma_E$. As for the Mathieu equation, we introduce a scale $\mu$, $\log2\epsilon=\log2\mu+\log(\epsilon/\mu)$, so that
\begin{equation}
 \Lambda(\mu)=\log2\mu+\gamma_E+\log\frac\epsilon\mu .
\end{equation}
The first factor does not depend on $\epsilon$ and is absorbed into the near-zone coefficient, as in $c_0(\mu)$: it gives the tidal response at the scale $\mu$, and $\log2\mu$ is the matching logarithm~\cite{Saketh:2023bul}.
The second factor contains the propagation logarithm $\log(\epsilon/\mu)$, the analogue of $t-\mu$. The product does not depend on $\mu$. Sec.~\ref{sec:qnm} uses $\mu=\epsilon_q$, equivalently $\mu=|\epsilon_q|$ with the phase $\ii\arg\omega_q$ included in the matching constant, which gives $\Lambda=\Lambda_q$.

\section{Evaluating the PM coefficients}
\label{app:everyorder}
We explain how Eq.~\eqref{eq:Pn} is evaluated. Its last term is the sum of $\Phi^{\rm R}_n$ over the waves $\ell>L_n$:
\begin{equation}
    \sum_{\ell>L_n}\wpp\,\Phi^{\rm R}_n\bigl(\ell+\tfrac12\bigr)=\frac12\sum_{|\lambda_0|\le n/2}\operatorname*{Res}_{\lambda=\lambda_0}\Bigl[\Phi^{\rm R}_n(\lambda)\,K^\pm_{L_n}(\lambda)\Bigr] \, ,
    \label{eq:resterm}
\end{equation}
where the kernels $K^\pm_{L_n}$ are obtained from Eq.~\eqref{eq:Kpm} by removing the low waves $\ell\le L_n$:
\begin{equation}
    G_{L}(\ell,x)=G(\ell,x)-\sum_{\ell'=2}^{L}\frac{\wpp[\ell']}{\ell'-\ell} \, ,\qquad
    K^\pm_{L}(\lambda)=G_{L}\bigl(\lambda-\tfrac12,x\bigr)\pm G_{L}\bigl(-\lambda-\tfrac12,x\bigr) \, .
    \label{eq:KL}
\end{equation}

Eq.~\eqref{eq:resterm} follows as in Sec.~\ref{sec:nonpert}: at fixed order $\Phi^{\rm R}_n$ has only poles, at the lattice points $|\lambda_0|\le n/2$, so opening the contour leaves their residues.
Since $\Phi^{\rm R}$ is a known function of $\nu$, the residues are computed in $\nu$, with $\lambda(\nu)$ from Eq.~\eqref{eq:Jofa}:
\begin{equation}
    \operatorname*{Res}_{\lambda=\lambda_0}\Bigl[\Phi^{\rm R}_n(\lambda)\,K^\pm_{L_n}(\lambda)\Bigr]=\operatorname*{Res}_{\nu=\lambda_0-\frac12}\Bigl[\Phi^{\rm R}(\nu)\,K^\pm_{L_n}\bigl(\lambda(\nu)\bigr)\,\lambda'(\nu)\Bigr]_{\epsilon^n}  \, .
    \label{eq:resnu}
\end{equation}
\paragraph*{First order.}
At first order only the Coulomb phase contributes, through the first term of Eq.~\eqref{eq:Pn}. Up to a constant, which drops out of the Abel sum,
\begin{equation}
    [\epsilon]\,\Phi^{\rm N}=-\psi(\ell-1)-\psi(\ell+3)=-2\psi(\ell+1)+\frac1{\ell-1}+\frac1\ell-\frac1{\ell+1}-\frac1{\ell+2} \, .
    \label{eq:coulomb1}
\end{equation}
The polygamma term is an integral of $W$, and the rational terms are values of $G$ at integer points, where we omit the argument $x$:
\begin{equation}
    \begin{aligned}
    \sum_{\ell\ge2}\wpp\,\psi(\ell+1)&=-\int_0^1\!\dd\zeta\,\frac{\zeta^2\,W(\zeta,x)}{1-\zeta}=-\frac{1+4x^2-5x^4+4x^2(2+x^2)\log x}{2\,x^2(1-x^2)^4} \, ,\\
    G(1)+G(0)-G(-1)-G(-2)&=\frac{-8+11x^2-4x^4+x^6-4\,(2+x^2)\log x}{(1-x^2)^4} \, .
    \end{aligned}
    \label{eq:P1pieces}
\end{equation}
The logarithm cancels, 
and the coefficient is the Newtonian term,
\begin{equation}
 \Pn[1]=\frac1{x^2} \, .
 \label{eq:P1}
\end{equation}
\paragraph*{Second order.}
At second order there are no low waves, and the Coulomb phase~\eqref{eq:coulomb} does not contribute, since it is odd in $\epsilon$ at fixed $\nu$. Only Eq.~\eqref{eq:resterm} is left, with $\Phi^{\rm R}_2=-\pi\nu_2$. By Eq.~\eqref{eq:nu2}, $\nu_2$ has simple poles at $\lambda_0=0,\pm\frac12,\pm1$, so that
\begin{equation}
    \Pn[2]=\pi\left(\frac{347}{64}\,G\bigl(-\tfrac12\bigr)+\frac{225}{128}\Bigl[G\bigl(\tfrac12\bigr)+G\bigl(-\tfrac32\bigr)\Bigr]-4\,\bigl[G(0)+G(-1)\bigr]\right) \, .
    \label{eq:P2res}
\end{equation}
The values at $0$ and $\frac12$ contain a logarithm and elliptic integrals (Eqs.~\eqref{eq:Gzero} and~\eqref{eq:Ghalf}). Those at $-1$ and $-\frac32$ contain the opposite ones, which cancel in the pairs of the even kernel:
\begin{equation}
    G(0)+G(-1)=\frac{4+x}{2\,x(1+x)^4} \, ,\qquad
    G\bigl(\tfrac12\bigr)+G\bigl(-\tfrac32\bigr)=\frac{2\,(15+16x+4x^2)}{15\,x(1+x)^4} \, .
    \label{eq:Gpairs}
\end{equation}
With $G(-\frac12)$ of App.~\ref{app:letters}, the coefficient is rational:
\begin{equation}
 \Pn[2]=\frac{\pi\,(15+28x+15x^2)}{16\,x\,(1+x)^4} \, .
 \label{eq:P2}
\end{equation}
At higher orders these cancellations no longer occur in general, and the functions of Sec.~\ref{sec:fspace} appear. 

\paragraph*{The band edge.}
Deriving the formulas of the band-edge paragraph of Sec.~\ref{sec:qnm} is straightforward.
At $\epsilon_c$ the quadrupole index reaches $\nu=\frac32$, where it meets its partner $3-\nu$.
The value of $\epsilon_c$ follows from Eq.~\eqref{eq:Jofa} with $\ell(\ell+1)=6$ at $\nu=\frac32+\eta$, in the limit $\eta\to0$, since the condition vanishes linearly in $\eta$ there; this gives $\epsilon_c\simeq 0.74$.
Since $\nu$ depends on $\epsilon^2$ and the edge as:
\begin{equation}
    \nu-\tfrac32\propto\left(1-\frac{\epsilon^2}{\epsilon_c^2}\right)^{1/2} \, .
    \label{eq:nuedge}
\end{equation}
A phase regular in $\nu$ at $\frac32$ would then contain $(1\mp\epsilon/\epsilon_c)^{1/2}$, whose PM expansion decreases as $n^{-3/2}$.
This is the case for the far-zone phase~\eqref{eq:farzone}, and for the complete phase at $\Lambda=\Lambda(\epsilon)$, which is even in $\nu-\frac32$, so that the edge cancels.
At $\Lambda=\Lambda(\epsilon)$ the numerator and the denominator of Eq.~\eqref{eq:neardef} both vanish linearly in $\nu-\frac32$ at the edge, and their ratio is regular.
Since $\bar K/K\propto(2\epsilon)^{2\nu+1}$, fixing $\Lambda=\Lambda_q$ multiplies $\bar K/K$ by $e^{2(\nu-\ell)(\Lambda_q-\Lambda(\epsilon))}$.
Then numerator and denominator no longer vanish at the same point: their zeros move to $|\nu-\frac32|\approx0.02$.
Farther from the edge, $\Phi^{\rm near}_2$ contains a simple pole at $\nu=\frac32$, with residue proportional to $\Lambda_q-\Lambda(\epsilon_c)$.
The coefficient of order $n$ probes $|\nu-\frac32|\sim n^{-1/2}$.
With Eq.~\eqref{eq:nuedge}, the pole gives $(1\mp\epsilon/\epsilon_c)^{-1/2}$.
Selecting the PM coefficient:
\begin{equation}
    [\epsilon^n]\Bigl(1\mp\frac{\epsilon}{\epsilon_c}\Bigr)^{-1/2}=\frac{\Gamma(n+\frac12)}{\Gamma(\frac12)\,n!}\,(\pm\epsilon_c)^{-n}\simeq\frac{(\pm\epsilon_c)^{-n}}{\sqrt{\pi n}} \, ,
\end{equation}
so the two edges contribute terms proportional to $n^{-1/2}(\pm\epsilon_c)^{-n}$; the edge at $-\epsilon_c$ alternates in sign.
The mode contributes Eq.~\eqref{eq:largeorder}, of magnitude $5/(n|\epsilon_q|^n)$, so the ratio of the two grows as
\begin{equation}
    \frac{n^{-1/2}\epsilon_c^{-n}}{n^{-1}|\epsilon_q|^{-n}}=\sqrt n\,\Bigl|\frac{\epsilon_q}{\epsilon_c}\Bigr|^n \, ,\qquad \Bigl|\frac{\epsilon_q}{\epsilon_c}\Bigr|\simeq1.038 \, .
\end{equation}
The growth per order is slow, and the amplitude of the band-edge terms is small, so the mode dominates up to about 30PM, and the band edge at higher orders (Fig.~\ref{fig:largeorder}). 
\section{Elliptic integrals and modular forms}
\label{app:letters}
We show on examples how the functions of Eq.~\eqref{eq:fspres} arise, and how its elliptic integrals are related to the modular letters of Eq.~\eqref{eq:alphabet}.

\paragraph*{The two sectors.}
By Eq.~\eqref{eq:Gmellin}, the resolvent is both a sum over partial waves and an integral of $W$. At an integer point the integral gives a logarithm,
\begin{equation}
    G(0,x)=\sum_{\ell\ge2}\frac{\wpp}{\ell}=\int_0^1\!\dd Z\,Z\,W(Z,x)=\frac{2-10x+10x^2-3x^3+x^5-2x\,(1+2x^2)\log x}{2\,x\,(1-x^2)^4} \, ,
    \label{eq:Gzero}
\end{equation}
and at a half-integer point complete elliptic integrals,
\begin{equation}
    G\bigl(\tfrac12,x\bigr)=\sum_{\ell\ge2}\frac{\wpp}{\ell-\frac12}=\int_0^1\!\dd Z\,\sqrt Z\;W(Z,x)=\frac{15+16x+4x^2}{15\,x(1+x)^4}+\frac{2\,(15+34x^2-x^4)\,K-4\,(19+6x^2-x^4)\,E}{15\,(1-x^2)^4} \, .
    \label{eq:Ghalf}
\end{equation}
The elliptic integrals come from the two square roots of the integrand, $\sqrt Z$ and $R$, which define the curve~\eqref{eq:curve}. Not every half-integer point is elliptic: $G(-\frac12,x)=1/x(1+x)^4$.

\paragraph*{Modular letters.}
The modular letters and the elliptic integrals are the same functions in two variables, $\tau$ and $x$. With $K=K(1-x^2)$ and $\tau$ the elliptic period of Eq.~\eqref{eq:tau},
\begin{equation}
    \vartheta_3^2=\frac{2K}\pi \, ,\qquad \vartheta_2^4=(1-x^2)\,\vartheta_3^4 \, ,\qquad \vartheta_4^4=x^2\,\vartheta_3^4 \, ,\qquad
    \dd\tau=\frac{\ii\pi}{2}\,\frac{\dd\log x}{(1-x^2)\,K^2} \, .
    \label{eq:thetadict}
\end{equation}
At weight two the period cancels, and the letters are those of the harmonic polylogarithms:
\begin{equation}
    \vartheta_2^4\,\dd\tau=\frac{2\ii}\pi\,\dd\log x \, ,\qquad
    \bigl(\vartheta_3^2\vartheta_4^2\pm\vartheta_4^4\bigr)\,\dd\tau=\mp\frac{2\ii}\pi\,\dd\log(1\mp x) \, .
    \label{eq:dlogtheta}
\end{equation}
At weight three and four one and two powers of the period are left:
\begin{equation}
    \vartheta_2^4\vartheta_3^2\,\dd\tau=\frac{4\ii}{\pi^2}\,K\,\dd\log x \, ,\qquad
    \vartheta_2^4\vartheta_4^2\,\dd\tau=\frac{4\ii}{\pi^2}\,K\,\dd x \, ,\qquad
    \vartheta_2^4\vartheta_4^4\,\dd\tau=\frac{8\ii}{\pi^3}\,K^2\,x\,\dd x \, .
    \label{eq:letterK}
\end{equation}
In Eq.~\eqref{eq:fspres} the iterated integrals are written in $\tau$, where the integrands are a fixed set of seven functions, and the periods $K$ and $E$ appear only as prefactors. The simplest ones are
\begin{equation}
    \mathcal I\bigl(\vartheta_2^4;\tau\bigr)=\frac{2\ii}\pi\,\log x \, ,\qquad
    \mathcal I\bigl(\vartheta_2^4\vartheta_3^2;\tau\bigr)=\frac{4\ii}{\pi^2}\int_1^x\!\frac{\dd x'}{x'}\,K(1-x'^2) \, ,
 \label{eq:simplestI}
\end{equation}
the first a polylogarithm, the second elliptic.

\paragraph*{Lambert series.}
As functions of $q$, the letters are Lambert series:
\begin{equation}
    \begin{gathered}
    \vartheta_2^4=16\!\!\sum_{n\ {\rm odd}}\!\frac{nq^n}{1-q^{2n}} \, ,\quad
    \vartheta_4^4=1+8\sum_{n\ge1}\frac{(-1)^nnq^n}{1+q^n} \, ,\quad
    \vartheta_3^2\vartheta_4^2=\vartheta_4^4\big|_{q\to q^2}  \, ,\\
    \vartheta_2^4\vartheta_3^2=16\sum_{n\ge1}\frac{n^2q^n}{1+q^{2n}} \, ,\quad
    \vartheta_2^4\vartheta_4^2=16\sum_{n\ge1}\frac{(-1)^{n+1}n^2q^n}{1+q^{2n}}  \, ,\quad
    \vartheta_2^4\vartheta_4^4=16\sum_{n\ge1}\frac{(-1)^{n+1}n^3q^n}{1-q^{2n}} \,  .
    \end{gathered}
    \label{eq:lambert}
\end{equation}
The coefficient of $q^N$ is a sum over the divisors $n$ of $N$ of $n^{k-1}$, up to signs. This is the expansion of an Eisenstein series of weight $k$~\cite{Zagier2008}; a cusp form has no such expansion. Integrated term by term, Eq.~\eqref{eq:lambert} gives the iterated integrals~\eqref{eq:iterated} as series in $q$, which converge fast near backward scattering, $x\to1$, where $q\to0$.

\section{Absorption}
\label{app:absorption}

The imaginary part of the $N$ matrix is the absorption by the horizon. By Eq.~\eqref{eq:Phi}, $\Imm\Phi_\ell=-\log|S^O_\ell|$, so in terms of the fraction absorbed, $\Gamma_\ell=1-|S^O_\ell|^2=1-|S^E_\ell|^2$, at every frequency
\begin{equation}
    \Imm\Ncal_{+-}=0    \, ,\qquad
    \Imm\Ncal_{++}=-\frac{\pi}{\omega}(1-x^2)^2\sum_\ell\wpp\, \log(1-\Gamma_\ell) \, .
    \label{eq:noabs}
\end{equation}
Each wave starts to absorb at the leading order of the near zone \cite{Starobinsky:1973churilov,Page:1976df},
\begin{equation}
    \Imm\Phi_\ell=b_\ell\,\epsilon^{2\ell+2} \, ,\qquad b_\ell=2\Bigl(\frac{2^\ell\,\ell!\,(\ell-2)!\,(\ell+2)!}{(2\ell)!\,(2\ell+1)!}\Bigr)^2  \, .
    \label{eq:bl}
\end{equation}
At order $\epsilon^n$ only $\ell\le L_n$ absorb, so $\Imm\Pn=-\frac12\sum_{\ell\le L_n}\wpp[\epsilon^n]\log(1-\Gamma_\ell)$ is a polynomial in $x^2$ of degree $\le L_n-2$:
\begin{equation}
    \Imm\Pn[6]=\frac2{45} \, ,\qquad \Imm\Pn[7]=\frac{2\pi}{45} \, ,\qquad
    \Imm\Pn[8]=\frac{428343-280x^2}{1323000}-\frac{214}{4725}\Lambda+\frac{4\pi^2}{135} \, .
 \label{eq:absfirst}
\end{equation}
The first is the quadrupole alone, $\Imm\Pn[6]=w_2b_2$, and agrees with Ref.~\cite{Correia:2026utp}.

\section{Light ring}
\label{app:lightring}

We derive Eq.~\eqref{eq:lightringmain} from Eq.~\eqref{eq:master}. With $\phi:=\pi-\theta$, near backward scattering ($\phi \rightarrow 0$) and for $\lambda \gg 1$, at fixed $\lambda \phi$ the kernel simplifies. Since $\cos\frac\theta2=\sin\frac\phi2\simeq\frac\phi2$, and $(\frac52-\lambda)_k(\frac52+\lambda)_k\simeq(-\lambda^2)^k$, each term of the hypergeometric series depends only on $\lambda\phi$:
\begin{equation}
    {}_2F_1\Bigl(\tfrac52-\lambda,\tfrac52+\lambda;5;\cos^2\tfrac\theta2\Bigr)\simeq\sum_{k\ge0}\frac{1}{(5)_k\,k!}\Bigl(-\frac{\lambda^2\phi^2}{4}\Bigr)^k=\frac{384\,J_4(\lambda\phi)}{(\lambda\phi)^4} \, ,
\end{equation}
therefore
\begin{equation}
    \cos^4\!\tfrac\theta2\,K^-_\theta(\lambda)\simeq\frac{2\pi\lambda\,J_4(\lambda\phi)}{\cos\pi\lambda} \,  .
    \label{eq:kernelbessel}
\end{equation}
Moreover
\begin{equation}
     \frac1{\cos\pi\lambda}=2\sum_{k\ge0}(-1)^ke^{\ii\pi(2k+1)\lambda}\quad(\Imm\lambda>0) \,,
    \label{eq:seccos}
\end{equation}
each term of this expansion is interpreted as a wave that has circled the black hole $k+\frac12$ times.
Along the cuts in Eq.~\eqref{eq:master} the exponential decays as $e^{-\pi(2k+1)\Imm u}$, while $u\,J_4(u\phi)$ varies slowly, since $|u|\gg1$ and $\phi\ll1$, so it can be taken at the endpoint:
\begin{equation}
   \sum_k (-1)^k\int_{\lambda'}^{\lambda'+\ii\infty}\!\dd u\,u\,J_4(u\phi)\,e^{\ii\pi(2k+1)u}\simeq \sum_k(-1)^k\lambda'J_4(\lambda'\phi)\,\frac{\ii\,e^{\ii\pi(2k+1)\lambda'}}{\pi(2k+1)} \, = \frac{\ii}{\pi}\,\lambda'J_4(\lambda'\phi) \arctan(e^{\ii\pi \lambda'}) \, .
\end{equation}
Large $\lambda$ is not by itself a high-frequency limit, but it is reached at high frequency, since in the eikonal limit the Regge poles sit at~\cite{Dolan:2009nk}
\begin{equation}
    \lambda_j\simeq\frac{3\sqrt3}2\epsilon+\ii \left(j+\frac12 \right) + \mathcal{O}\left(\epsilon^{-1}\right) \qquad \text{with} \qquad j = 0, 1, \dots
    \label{eq:reggelight}
\end{equation}
so that $|u|\gtrsim\frac{3\sqrt3}2\epsilon$ along their cuts. The cut of a point $\lambda'$ is weighted by $e^{-\pi\Imm\lambda'}$: the algebraically special points have $\Imm\lambda'\sim\epsilon^{1/4}$ and are exponentially suppressed, and the Regge zeros are negligible. To leading order in $1/\epsilon$ only the Regge poles contribute, with $c_{\lambda_j}=1$, and
\begin{equation}
    \Ncal_{++}(\theta)\simeq-\frac{8\pi}{\omega}\sum_{j}\lambda_j\arctan\bigl(e^{\ii\pi\lambda_j}\bigr)\,J_4\bigl(\lambda_j \phi \bigr) \, .
    \label{eq:backward}
\end{equation}
Inserting the light-ring positions of the poles, Eq.~\eqref{eq:reggelight}, at leading order $\lambda_j\simeq\frac{3\sqrt3}2\epsilon$ in the prefactor and in the Bessel function, while $\arctan(e^{\ii\pi\lambda_j})\simeq e^{\ii\pi\lambda_j}$ and $e^{\ii\pi\lambda_j}=e^{\frac{3\sqrt3}2\ii\pi\epsilon}\,e^{-\pi(j+\frac12)}$.
Then the sum over $j$ is geometric,
\begin{equation}
    \sum_{j\ge0}e^{-\pi(j+\frac12)}=\frac{e^{-\pi/2}}{1-e^{-\pi}}=\frac1{2\sinh\frac\pi2} \, ,
\end{equation}
and with $\frac{3\sqrt3}{2}\epsilon/\omega=3\sqrt3\,GM$ gives Eq.~\eqref{eq:lightringmain}.

\end{document}